\pdfoutput=1
\documentclass[11pt,a4paper]{article}
\usepackage[margin=2.4cm]{geometry}
\usepackage[T1]{fontenc}
\usepackage{lmodern}
\usepackage{amsmath,amssymb}
\usepackage{graphicx}
\usepackage{booktabs,multirow,threeparttable,array}
\usepackage[section]{placeins}
\usepackage[font=small,labelfont=bf]{caption}
\usepackage{xcolor}
\usepackage{microtype}
\usepackage{authblk}
\usepackage[numbers,sort&compress]{natbib}
\usepackage[colorlinks=true,linkcolor=blue!50!black,citecolor=blue!50!black,urlcolor=blue!50!black]{hyperref}

\graphicspath{{figs/}}

\newcommand{\gagg}{g_{a\gamma\gamma}}
\newcommand{\sinth}{\sin^2 2\theta}
\newcommand{\keV}{\,\mathrm{keV}}
\newcommand{\eV}{\,\mathrm{eV}}
\newcommand{\Ms}{\,\mathrm{Ms}}
\newcommand{\GeVinv}{\,\mathrm{GeV}^{-1}}
\newcommand{\Dunit}{\,\mathrm{GeV\,cm^{-2}\,sr^{-1}}}
\newcommand{\Dmw}{D_{\rm MW}}
\newcommand{\Dcl}{D_{\rm cl}}

\title{\textbf{Searching for Dark Matter Lines\\ in the Public XRISM Archive and Prospects}}
\author{Wen Yin}
\author{Yutaka Fujita}
\author{Yuichiro Ezoe}
\author{Yoshitaka Ishisaki}
\affil{Department of Physics, Tokyo Metropolitan University, Tokyo 192-0397, Japan}
\date{ \today}

\begin{document}
\maketitle

\begin{abstract}
\noindent
KeV dark matter particles can produce an X-ray line whose energy and width are fixed by kinematics.
We search for this line in all public XRISM data as of November 2026: 211 Resolve pointings (28.1\,Ms), complemented by 204 Xtend pointings (25.0\,Ms), by applying the double narrow-line method proposed by the same authors~\cite{Yin:2025xad}. 
Using an exact Poisson likelihood with pointing-by-pointing background models, Galactic absorption and a look-elsewhere correction estimated with simulations, we find no evidence for a decay line for dark matter masses $m=3.8$--$23.6\keV$.
The resulting $95\%$ confidence-level limits, typically $\gagg\lesssim (1.1$--$3.5)\times10^{-18}\GeVinv$ for axion-like particles and $\sinth\lesssim 3\times10^{-13}$--$3\times10^{-11}$ for sterile neutrinos at $m=7$--$20\keV$, lie within a factor of two to three of the limits from XMM-Newton, NuSTAR and eROSITA for the same halo model.
We show that the low-extinction ``Limiting Window'' is the efficient target for XRISM, a Milky-Way \emph{dark window}. At $m\simeq 8$--$16\keV$, $1\Ms$ there carries $2.5$ times the information of the entire present archive. We estimate the sensitivity of a dedicated observation of this window.
\end{abstract}

\section{Introduction}
\label{sec:intro}

The nature of dark matter is unknown~\cite{Cirelli:2024ssz}.
If dark matter particles decay into two particles, one of which is a photon, the photon is monochromatic in the rest frame, $E=m/2$, and the signal is a narrow line on top of smooth backgrounds.
Two benchmarks are axion-like particles (ALPs)~\cite{Jaeckel:2010ni,Ringwald:2012hr,Arias:2012az,Graham:2015ouw,Marsh:2015xka,Irastorza:2018dyq,DiLuzio:2020wdo,OHare:2024nmr,Albertus:2026fbe,Arza:2026rsl}, which decay into two photons with a rate fixed by the photon coupling $\gagg$, and sterile neutrinos~\cite{Dodelson:1993je,Shi:1998km,Boyarsky:2009ix,Abazajian:2012ys,Drewes:2016upu,Abazajian:2017tcc,Boyarsky:2018tvu}, which decay into a neutrino and a photon with a rate fixed by the active--sterile mixing angle $\theta$~\cite{Pal:1981rm}.
For masses in the keV range the line of ALPs~\cite{Nakayama:2014cza,Takahashi:2020bpq,Takahashi:2020uio,Sakurai:2021ipp,Yin:2024txg} and of sterile neutrinos~\cite{Abazajian:2001vt,Moroi:2020has,Yin:2024trc} falls in the X-ray band.

Such lines have been searched for in the X-ray background, galaxy clusters, nearby galaxies and the Milky-Way halo~\cite{Boyarsky:2005us,Boyarsky:2006zi,Watson:2006qb,Yuksel:2007xh,Loewenstein:2008yi,Horiuchi:2013noa,Tamura:2014mta,Riemer-Sorensen:2015kqa,Sekiya:2015jsa}.
For $m\simeq5$--$25\keV$ the strongest limits now come from long exposures of the Milky-Way halo, whose dark matter column is guaranteed in every direction, with XMM-Newton~\cite{Dessert:2018qih,Foster:2021ngm}, NuSTAR~\cite{Neronov:2016wdd,Perez:2016tcq,Ng:2019gch,Roach:2019ctw,Roach:2022lgo,Krivonos:2024yvm,Jeesun:2026ryo} and eROSITA~\cite{Fong:2024qeq}, and from eROSITA observations of the Large Magellanic Cloud~\cite{TerolCalvo:2026nlr}.
An unidentified line at $3.5\keV$ was reported in stacked galaxy clusters, the Perseus cluster and M31~\cite{Bulbul:2014sua,Boyarsky:2014jta}, and later toward the Galactic center (GC)~\cite{Boyarsky:2014ska} and in the Milky-Way halo~\cite{Cappelluti:2017ywp,Boyarsky:2018ktr}; it can be interpreted as the decay of a $7\keV$ sterile neutrino or ALP~\cite{Higaki:2014zua,Jaeckel:2014qea,Nakayama:2014cza}.
Other searches did not find it~\cite{Malyshev:2014xqa,Anderson:2014tza,Riemer-Sorensen:2014yda,Tamura:2014mta,Sekiya:2015jsa,Hitomi:2016mun,Dessert:2018qih,Sicilian:2020glg,Foster:2021ngm,XRISM:2025lzv} or found weaker or target-dependent evidence~\cite{Urban:2014yda,Ruchayskiy:2015onc}, such as excesses in three of 117 clusters but none in the joint fit of the other 114~\cite{Bhargava:2020fxr}, and atomic origins~\cite{Jeltema:2014qfa,Gu:2015gqm,Shah:2016efh}, the blank-sky limit of Ref.~\cite{Dessert:2018qih} (see the comments in Refs.~\cite{Abazajian:2020unr,Boyarsky:2020hqb}) and the original detections~\cite{Dessert:2023fen} are debated.
One reason is that CCD spectrometers, with a resolution of $\sim100\eV$, cannot resolve a dark matter line or separate it from atomic lines, so that the interpretation of an excess rests on its energy and on the assumed distribution of the dark matter.

High-resolution spectroscopy changes this situation.
The dark matter of the Milky Way moves with velocities of order $10^{-3}c$, so that a spectrometer with a resolving power of $\sim10^{3}$ can measure the width of a decay line and its Doppler shift due to the motion of the Sun~\cite{Speckhard:2015eva,Powell:2016zbo}.
Microcalorimeters on a sounding rocket~\cite{XQC:2015mwy} and on Hitomi~\cite{Hitomi:2016mun,Dessert:2023vyl,Fukuichi:2024iyc} have been used for such searches, the prospects for XRISM~\cite{Tashiro:2022ful,XRISMScienceTeam:2020rvx} have been studied in Refs.~\cite{Lovell:2019aol,Zhong:2020wre,Lovell:2023olv,Dessert:2023vyl,Lovell:2024qwb,Zhou:2024sto}, and spectrographs of similar or higher resolving power are used to search for eV-mass dark matter in the infrared and optical~\cite{Bessho:2022yyu,Yin:2023uwf,Yin:2024lla,Regis:2020fhw,Todarello:2023hdk,Roy:2023omw,Janish:2023kvi}.
The Resolve microcalorimeter onboard XRISM\footnote{The mission and the instrument are described in M.~Tashiro et al., Proc.\ SPIE \textbf{11444} (2020) 1144422, \href{https://doi.org/10.1117/12.2565812}{doi:10.1117/12.2565812}, and Y.~Ishisaki et al., Proc.\ SPIE \textbf{12181} (2022) 121811S, \href{https://doi.org/10.1117/12.2630654}{doi:10.1117/12.2630654}.} has a resolution of about $4.5\eV$ (FWHM) in orbit~\cite{XRISM:2024dco}.
In Ref.~\cite{Yin:2025xad} the authors pointed out that at this resolution a decay signal toward a galaxy cluster is a \emph{double narrow line}: the line from the Milky-Way halo, at $m/2$ shifted by the motion of the Sun, and the line from the cluster, at $(m/2)/(1+z)$ and broadened by its velocity dispersion, with an energy splitting and a flux ratio predicted by the dark matter distribution.
We applied this method to the XRISM observation of the Centaurus cluster~\cite{XRISM:2025axf}.

Since then the public XRISM archive has grown rapidly, and every Resolve pointing is an observation of the Milky-Way halo with a known Doppler shift.
The XRISM collaboration found no unidentified line in the stacked spectrum of ten galaxy clusters ($3.75\Ms$)~\cite{XRISM:2025lzv}; its limit on the $3.5\keV$ line is a factor of $3$--$4$ below that of Hitomi~\cite{Hitomi:2016mun} but still about five times above the strength reported from XMM-Newton cluster samples~\cite{Bulbul:2014sua}.
Zadorozhna, Malyshev and Ruchayskiy searched low count-rate pointings for a line from the Milky-Way halo at $3.48$--$3.56\keV$, obtained limits stronger than those of the cluster stack, and found a residual at $3.531\keV$ with a local significance of about $3\sigma$ and a global significance of 2.0$\sigma$ over their 3.48--3.56 keV search band~\cite{Zadorozhna:2026cxk}.

In this paper we apply the double narrow-line method to all public XRISM data as of November 2026: 211 Resolve pointings ($28.1\Ms$), complemented by 204 Xtend pointings ($25.0\Ms$).
We find no evidence for a decay line at $m=3.8$--$23.6\keV$ and obtain limits on $\gagg$ and $\sinth$ that are within a factor of two to three of the limits from XMM-Newton, NuSTAR and eROSITA; to make this comparison on the same footing, we quote one-sided $95\%$ limits and adopt the Milky-Way halo model of the NuSTAR and eROSITA analyses.
For the $3.5\keV$ line, a line of the originally reported strength, $\sinth\simeq7\times10^{-11}$~\cite{Bulbul:2014sua}, would appear at about $3\sigma$ in the Resolve data and at $4\sigma$ with Xtend.
Including Xtend, we exclude it by $2.9\sigma$ or more at all line energies of $3.51$--$3.58\keV$ in our standard analysis ($2.6\sigma$ or more if the K~XVIII and Cl~XVII lines are modelled; Appendix~\ref{app:kxviii}); Resolve alone shows a local excess of $2.2\sigma$ with this strength at $3.516\keV$ ($p_{\rm global}=0.42$ within $3.47$--$3.58\keV$), close to the energy found in Refs.~\cite{Boyarsky:2014jta,Cappelluti:2017ywp}, which Xtend does not support.

We also find that most of the sensitivity of the archive comes from 13 pointings toward the GC.
This leads us to the low-extinction ``Limiting Window'' near the GC~\cite{Berg:2009wh,Revnivtsev:2009cod}, which was used for a search for the $3.5\keV$ line with Chandra~\cite{Hofmann:2019ihc}, as the most efficient target for a dedicated XRISM observation; we call it the Milky-Way \emph{dark window}.

Sec.~\ref{sec:signal} summarizes the signal, Sec.~\ref{sec:analysis} the data and the analysis, and Sec.~\ref{sec:results} the results; Sec.~\ref{sec:future} discusses future observations and Sec.~\ref{sec:conclusions} concludes.
The analysis is described in detail in Appendix~\ref{app:analysis}, and the $D$-factors of the pointings are listed in Appendix~\ref{app:dfactors}.
The other appendices give the comparison with Ref.~\cite{Zadorozhna:2026cxk} (Appendix~\ref{app:z26}), an analysis with the K~XVIII lines at $3.5\keV$ modelled (Appendix~\ref{app:kxviii}), tables of our limits (Appendix~\ref{app:tables}), the combination with existing limits (Appendix~\ref{app:combination}) and a test of the Xtend background (Appendix~\ref{app:xtend}).

\section{Dark matter lines in XRISM pointings}
\label{sec:signal}

\paragraph{Flux and $D$-factor.}
A dark matter particle of mass $m$ that decays with rate $\Gamma$ into $q$ photons of energy $m/2$ ($q=2$ for an ALP and $q=1$ for a sterile neutrino) produces in a field of view (FoV) the photon flux~\cite{Yin:2025xad}
\begin{equation}
\frac{d\Phi}{dE}=\frac{q\,\Gamma}{4\pi m}\int_{\rm FoV}\! d\Omega \int_{\rm l.o.s.}\! ds\;\rho(s,\Omega)\,f(E;s,\Omega),
\label{eq:flux}
\end{equation}
where $\rho$ is the dark matter density and $f$ the normalized photon spectrum set by the dark matter motion.
The dependence on the dark matter distribution is contained in the $D$-factor~\cite{Combet:2012tt,Evans:2016xwx}, $D\equiv\int_{\rm FoV}d\Omega\int ds\,\rho\simeq\Delta\Omega\,\bar D$, where $\bar D$ is the column per steradian.
The line fluxes from the Milky-Way halo and from a galaxy cluster at redshift $z$ are
\begin{equation}
\Phi_{\rm MW}=\frac{q\,\Gamma}{4\pi m}\,\Dmw ,\qquad
\Phi_{\rm cl}=\frac{q\,\Gamma}{4\pi m}\,\frac{\Dcl}{(1+z)^{3}} ,
\label{eq:fluxcl}
\end{equation}
where $\Dcl$ is the integral of the proper surface density of the cluster over the FoV; the factor $(1+z)^{-3}$ is the ratio $(1+z)\,d_A^2/d_L^2$ of the angular-diameter and luminosity distances that enters a photon-number flux.
For the two benchmarks~\cite{Pal:1981rm},
\begin{align}
\Gamma_a&=\frac{\gagg^2 m^3}{64\pi}\;\Rightarrow\;\Gamma_a^{-1}\simeq 4.2\times10^{24}\,{\rm yr}\left(\frac{10^{-18}\GeVinv}{\gagg}\right)^2\left(\frac{\rm keV}{m}\right)^3,\\
\Gamma_\nu&=\frac{9\,\alpha\,G_F^2}{1024\,\pi^4}\,\sinth\,m^5\;\Rightarrow\;\Gamma_\nu^{-1}\simeq 2.3\times10^{24}\,{\rm yr}\left(\frac{10^{-10}}{\sinth}\right)\left(\frac{\rm keV}{m}\right)^5 .
\end{align}
The data constrain $q\Gamma$.

\begin{figure}[tbp]
\centering
\includegraphics[width=\textwidth]{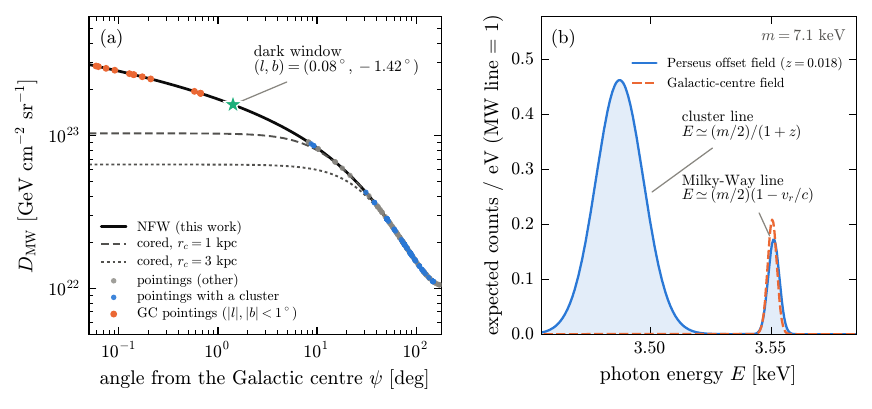}
\caption{(a) Milky-Way dark matter column per steradian versus the angle $\psi$ from the GC for our NFW profile (solid) and for cored profiles with $r_c=1$ and $3$\,kpc (dashed, dotted). Dots are the 211 Resolve pointings: the 13 GC pointings with $|l|,|b|<1^\circ$ (orange), those with a galaxy cluster (blue; Milky-Way column only) and others (grey). The star marks the dark window of Sec.~\ref{sec:future}. (b) Expected signal at $m=7.1\keV$ in a Perseus offset pointing ($z=0.018$, $\Dcl/\Dmw=13$; solid) and in a GC pointing (dashed), normalized to the Milky-Way line and including the line spread function.}
\label{fig:signal}
\end{figure}

\paragraph{Dark matter distribution.}
For the Milky Way we adopt the Navarro--Frenk--White (NFW) profile~\cite{Navarro:1995iw,Navarro:1996gj}, $\rho(r)=\rho_s/[(r/r_s)(1+r/r_s)^2]$, with a scale radius of $r_s=20\,{\rm kpc}$ and a local density of $\rho_\odot=0.4\,{\rm GeV\,cm^{-3}}$ at $R_\odot=8.1\,{\rm kpc}$, i.e.\ $\rho_s=0.32\,{\rm GeV\,cm^{-3}}$.
These are the local density and $R_\odot$ of the NuSTAR analysis of Ref.~\cite{Roach:2022lgo}, and the eROSITA analysis~\cite{Fong:2024qeq} and the XRISM analysis of Ref.~\cite{Zadorozhna:2026cxk} use the same $r_s$ and $\rho_\odot$ with $R_\odot=8.5$ and $8.2\,{\rm kpc}$, which changes the columns by a few percent.
We adopt this model so that our limits can be compared and combined with the existing ones on the same footing (Appendix~\ref{app:combination}).
The local density lies within the range of current determinations~\cite{Read:2014qva,deSalas:2020hbh}, and $R_\odot$ within $2\%$ of the measured value~\cite{Bland-Hawthorn:2016lwg,Gravity:2019nxk}.
The column $\bar D_{\rm MW}$ is $2.6\times10^{23}\Dunit$ at $\psi=0.1^\circ$ from the GC, $1.6\times10^{23}\Dunit$ at $1.4^\circ$, $1.6\times10^{22}\Dunit$ at $90^\circ$ and $1.0\times10^{22}\Dunit$ toward the anticentre (Fig.~\ref{fig:signal}(a)); the $D$-factors of the pointings are listed in Appendix~\ref{app:dfactors}.
The profile used in Ref.~\cite{Yin:2025xad} ($\rho_s=0.46\,{\rm GeV\,cm^{-3}}$, $r_s=14.4\,{\rm kpc}$, $\rho_\odot=0.33\,{\rm GeV\,cm^{-3}}$) has the same column toward the GC and one lower by a factor of $1.3$ at high latitudes.
The inner profile of the Milky Way is uncertain, and fits to its kinematics range from cored~\cite{Nesti:2013uwa} to contracted halos~\cite{Cautun:2019eaf} (see also Ref.~\cite{McMillan:2016jtx}): for $\rho_{\rm NFW}(r)\tanh(r/r_c)$ with $r_c=1$ ($3$)\,kpc, the column is reduced by a factor of $0.64$ ($0.40$) at $\psi=1.4^\circ$ and $0.39$ ($0.24$) at $0.1^\circ$, while high-latitude columns are unchanged.
When a galaxy cluster is in the field, we take the nearest MCXC cluster~\cite{Piffaretti:2010my} within $2\theta_{500}$ and model it as an NFW halo with the concentration of Ref.~\cite{Duffy:2008pz}.
This applies to 84 pointings ($z=0.0036$--$0.20$), in which the cluster column is typically several times the Milky-Way column ($\Dcl/\Dmw$ has a median of $3.9$ and reaches $14$; Table~\ref{tab:dcl}).

\paragraph{Line energies and widths.}
We assume a non-rotating halo and a solar velocity of $v_\odot=220\,{\rm km\,s^{-1}}$ toward $l=90^\circ$, so that the dark matter along a line of sight has a mean radial velocity $v_r=-v_\odot\cos b\sin l$~\cite{Speckhard:2015eva}, to which we add the radial velocity due to the Earth's orbital motion, i.e.\ minus the projection of the Earth's velocity on the line of sight, from the barycentric correction at the mid-time of each observation; the orbital motion of the satellite increases the line width by less than $0.3\%$.
The Milky-Way line is centred at $E_{\rm MW}\simeq(m/2)(1-v_r/c)$, i.e.\ shifted by up to $\pm0.07\%$ ($\pm2.6\eV$ at $3.5\keV$).
Its width follows from the velocity dispersion of the dark matter along the line of sight, which we compute from the Jeans equation of the NFW halo~\cite{Lokas:2000mu,Yin:2025xad}: $\sigma_v\simeq130\,{\rm km\,s^{-1}}$ at high latitudes and $\simeq70\,{\rm km\,s^{-1}}$ toward the GC.\footnote{Baryons would increase $\sigma_v$ in the inner Galaxy. Since the corresponding width, $\lesssim1.5\eV$ at $3.5\keV$, is below the instrumental width, doubling $\sigma_v$ would weaken our limits by only $7$--$14\%$ in $\gagg$.}
The cluster line is centred at $(m/2)/(1+z)$ and is broader, $\sigma_v\simeq500$--$1000\,{\rm km\,s^{-1}}$ (cf.\ the simulation of the Perseus cluster in Ref.~\cite{Lovell:2019aol}).
Both are convolved with the Gaussian core of the Resolve line spread function, $4.0$--$5.7\eV$ (FWHM) over $2$--$12\keV$.

\paragraph{Double narrow line.}
In a cluster pointing a decay therefore produces two lines separated by $\Delta E\simeq(m/2)(z-v_r/c)$ ($64\eV$ for Perseus at $m=7.1\keV$) with the flux ratio $\Dcl/[(1+z)^3\Dmw]$ (Fig.~\ref{fig:signal}(b)); elsewhere it produces the Milky-Way line alone, at an energy that differs between pointings according to $v_r$.
The template of every pointing is thus fixed up to the common normalization $q\Gamma$.
An instrumental line appears at a fixed detector energy and an atomic line of the target at a fixed rest-frame energy, whereas a decay signal must appear at the two predicted energies with the predicted ratio, and in all pointings with the predicted Doppler pattern~\cite{Speckhard:2015eva,Yin:2025xad}.
A joint fit of many pointings uses this information, which is not available to stacking analyses or to CCD spectrometers.

\section{Data and analysis}
\label{sec:analysis}

The analysis proceeds in five steps:
\begin{enumerate}\itemsep0pt
\item \emph{Spectra.} We select 211 Resolve pointings and extract one spectrum of the whole array for each.
\item \emph{Templates.} For each mass and pointing, the energies, widths and fluxes of the Milky-Way line and, if a cluster is in the field, of the cluster line follow from Sec.~\ref{sec:signal}. The only free signal parameter, common to all pointings, is $q\Gamma$.
\item \emph{Local fits.} In a narrow window around the predicted lines, the spectrum of each pointing is fitted with the template on top of a smooth background that is free in each pointing, after known instrumental and atomic lines have been masked. This gives a profile likelihood in $q\Gamma$ for each pointing.
\item \emph{Combination.} The profile likelihoods of all pointings, and the likelihood of the Xtend data, are added. Their sum gives the local significance and the upper limit at each mass.
\item \emph{Global significance and validation.} The look-elsewhere effect is evaluated by Monte Carlo, and the pipeline is tested with mock data and injected signals.
\end{enumerate}
This section summarizes each step; Appendix~\ref{app:analysis} gives the details, including the definition of the response and the numerical settings (Table~\ref{tab:analysis}).

\paragraph{Resolve data.}
We use all Resolve observations that were public at HEASARC on 20 November 2026 and taken with the open filter, except those of the categories ``solar system'' and ``special operations''.
From the cleaned event files of the pipeline processing~\cite{Doyle:2022iuh} we apply the recommended additional screening~\cite{XRISM:2024dco} and use high-resolution primary (Hp) events, excluding the calibration pixel, pixel~27, and pixel~7 during its noisy period in mid-2025.
Of the 311 observations, we discard 81 bright ones (an Hp rate above $2\,{\rm s^{-1}}$ at $2$--$10\keV$, where the event grades and the energy scale depend on the count rate~\cite{Mizumoto:2025cfk}, or event files too large for our bulk processing), 15 shorter than $5\,$ks and 4 without standard products on that date.
The remaining 211 pointings ($28.1\Ms$; Table~\ref{tab:data} and Fig.~\ref{fig:sky}(a)) are dominated by galaxy clusters, but include 13 pointings within $|l|,|b|<1^\circ$ of the GC ($1.1\Ms$), covering Sgr~A$^*$ and Sgr~A~East~\cite{XRISM:2024lis}, Sgr~B2, Sgr~C, the Radio Arc and survey fields.
All public data were taken through the closed gate valve, whose beryllium window absorbs most photons below $2\keV$~\cite{XRISM:2024dco,Sapienza:2024egq}.
Since the Milky-Way signal has a nearly uniform surface brightness over the $3'\times3'$ FoV, we use the effective area for a uniform surface brightness, $A(E)$ [Eq.~\eqref{eq:area}], which is $99\,{\rm cm^2}$ at $3.5\keV$ and $194\,{\rm cm^2}$ at $6\keV$, together with the Gaussian core of the line spread function and the fraction of Hp events of each pointing (median $0.989$); for the cluster line, whose surface brightness is not uniform, we integrate the NFW column over the pixels and use the same effective area (Appendix~\ref{app:analysis}).

\begin{table}[tbp]
\centering
\caption{Public Resolve pointings used in this work, by observation category of the XRISM master catalogue.}
\label{tab:data}
\begin{tabular}{lrr}
\toprule
category & pointings & exposure [Ms] \\
\midrule
groups and clusters of galaxies & 69 & 9.08 \\
non-jet-dominated AGN & 33 & 5.64 \\
supernova remnants & 32 & 5.55 \\
accreting white dwarfs and novae & 12 & 1.78 \\
stellar coronae, winds and young stars & 10 & 1.37 \\
Galactic diffuse emission and surveys & 13 & 1.09 \\
blazars and other jet-dominated AGN & 5 & 0.87 \\
extragalactic diffuse emission and surveys & 6 & 0.82 \\
black-hole and neutron-star binaries & 9 & 0.72 \\
calibration & 18 & 0.71 \\
others & 4 & 0.47 \\
\midrule
total & 211 & 28.08 \\
\quad of which within $|l|,|b|<1^\circ$ (GC) & 13 & 1.09 \\
\quad of which with an MCXC cluster in the FoV & 84 & 10.64 \\
\bottomrule
\end{tabular}
\end{table}

\begin{figure}[tbp]
\centering
\includegraphics[width=0.62\textwidth]{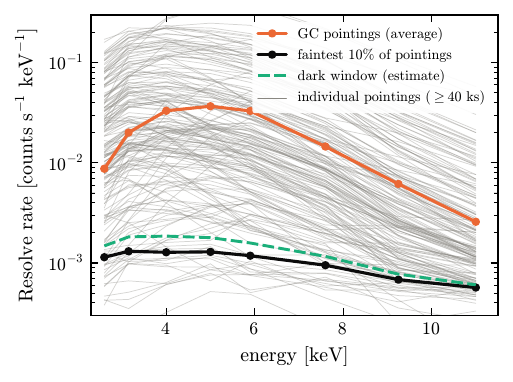}
\caption{Resolve Hp count-rate spectra (whole array, masked channels excluded) of the pointings with at least $40\,$ks (grey), the stack of the faintest $10\%$ (black) and the average of the 13 GC pointings (orange). The dashed line is our estimate for the dark window of Sec.~\ref{sec:future}.}
\label{fig:background}
\end{figure}

\paragraph{Background and masks.}
In a narrow energy window, the Resolve background consists of the non-X-ray background (NXB), about $10^{-3}\,{\rm counts\,s^{-1}\,keV^{-1}}$ over the array with instrumental lines of Cr, Mn, Fe, Ni, Cu and Au; a continuum of sky photons that is smooth on scales of $\sim0.1\keV$; and atomic lines of the target.
The faintest $10\%$ of the pointings with at least $40\,$ks give $1.1$--$1.3\times10^{-3}\,{\rm counts\,s^{-1}\,keV^{-1}}$ at $3$--$6\keV$, close to the NXB, while the GC pointings are $28$ times brighter at $4$--$6\keV$ (Fig.~\ref{fig:background}).
These levels determine where the sensitivity comes from (Sec.~\ref{sec:information}).

We model the background of each pointing locally.
As in Ref.~\cite{Yin:2025xad}, we do not fit a physical model of the whole spectrum: with the resolution of Resolve a decay line covers about $10\eV$, over which the continuum of any source is smooth, and the resolved atomic lines can be masked at little cost; for Xtend, whose lines are $30$ times broader, the background and the lines are modelled instead (see below).
For every mass and pointing we take a window centred between the predicted lines, with a total width of $\max(5\Delta E,\,80\eV+\Delta E)$, where $\Delta E$ is their separation, and describe the background by a polynomial times the relative effective area, of order $0$--$3$ depending on the number of counts.
Lines are masked rather than modelled: the instrumental lines; the strong atomic lines of AtomDB~\cite{Smith:2001he,Foster:2012hy}, always, at $z=0$ and at the cluster redshift; weaker atomic lines when they are detected above $3\sigma$ in the pointing, in a Poisson fit of the line together with a local continuum; and any feature above $6\sigma$.
A mass is skipped for a pointing if a predicted line centre is masked.
The median masked fraction of the $2$--$10\keV$ band is $33\%$, and the joint limit is defined for $78\%$ of our mass grid.
With this detection, $163$ weak lines are found in $54$ of the 211 pointings.

\paragraph{Galactic absorption.}
Since the dark matter is distributed along the line of sight, the transmission of the Milky-Way line is the density-weighted average
\begin{equation}
\mathcal{T}_{\rm MW}(E)=\frac{\int ds\,\rho(s)\,e^{-\sigma(E)N_{\rm H}(s)}}{\int ds\,\rho(s)},
\end{equation}
where $N_{\rm H}(s)$ is the column to the distance $s$ and $\sigma(E)$ the photoabsorption cross section~\cite{Wilms:2000ez}; cluster lines are absorbed by the full column.
At $|b|\geq10^\circ$ we place the H\,I column of HI4PI~\cite{Bekhti:2016fcs} in front of all the dark matter; at $|b|<10^\circ$ we double it for molecular gas and distribute it in a layer of half-thickness $0.15\,$kpc.
For the GC pointings we adopt $6\times10^{22}\,{\rm cm^{-2}}$ in front of the GC~\cite{Muno:2004bs}, a further $6\times10^{22}\,{\rm cm^{-2}}$ across the central molecular zone ($3\times10^{23}\,{\rm cm^{-2}}$ toward Sgr~B2 and Sgr~C), and the same foreground again behind it.
The transmission toward the GC fields is then $0.56$ at $3.5\keV$ and $0.88$ at $6\keV$ ($0.35$ and $0.75$ toward Sgr~B2 and Sgr~C), and above $0.96$ at $3.5\keV$ for $|b|\geq10^\circ$; these generous columns make our treatment conservative.

\paragraph{Likelihood.}
The expected counts in channel $E$ of pointing $i$ are
\begin{equation}
\mu_i(E)=B_i(E;\boldsymbol\theta_i)+\frac{q\Gamma\,T_i\,f_{{\rm Hp},i}\,A(E)}{4\pi m}\left[\mathcal{T}_{{\rm MW},i}\,D_{{\rm MW},i}\,g_{{\rm MW},i}(E)+\mathcal{T}_{{\rm cl},i}\,\frac{D_{{\rm cl},i}}{(1+z_i)^3}\,g_{{\rm cl},i}(E)\right],
\label{eq:counts}
\end{equation}
with the background polynomial $B_i$ and its coefficients $\boldsymbol\theta_i$, the exposure $T_i$, the Hp fraction $f_{{\rm Hp},i}$, the effective area $A$ (including the fraction of the line spread function in its Gaussian core), the $D$-factors over the active pixels, and the line profiles $g$ of Sec.~\ref{sec:signal} integrated over the channel.
We use the Poisson likelihood (C-statistic~\cite{Cash:1979vz}) of the $0.5\eV$ channels and compute the profile likelihood $C_i(q\Gamma)$ of each pointing by minimizing over $\boldsymbol\theta_i$ at each value of $q\Gamma$.
The pointings are combined as $\Delta C(q\Gamma)=\sum_i[C_i(q\Gamma)-C_i(0)]$.
The local significance is \begin{align} Z={\rm sign}(\widehat{q\Gamma})\sqrt{-\min\Delta C},\end{align} where $\widehat{q\Gamma}$ is the best fit, which may be negative.
All upper limits in this paper are one-sided limits at the $95\%$ confidence level, defined by $\Delta C(q\Gamma_{\rm up})-\min_{q\Gamma\geq0}\Delta C=2.71$~\cite{Wilks:1938dza,Chernoff:1954eli,Cowan:2010js}; the existing X-ray limits are also one-sided $95\%$ limits, those of Ref.~\cite{Foster:2021ngm} with a power constraint~\cite{Cowan:2011an}, whereas Ref.~\cite{Yin:2025xad} used $\Delta\chi^2=4$, which gives limits on $\gagg$ weaker by about $12\%$.
The scan covers $m=3.8$--$23.6\keV$ in steps of $\Delta\ln m=5\times10^{-4}$.

\paragraph{Look-elsewhere effect.}
The scan has $2846$ masses with a defined $Z$, which are correlated between neighbours.
We obtain the global $p$-value of an excess from Monte Carlo realizations of Gaussian sequences that have the measured autocorrelation of $Z(m)$ on the same mass grid (Appendix~\ref{app:analysis}), and cross-check it with the upcrossing method of Ref.~\cite{Gross:2010qma}.
A local excess needs $4.1\sigma$ for a global $p$-value of $0.05$ and $4.9\sigma$ for a global significance of $3\sigma$($p = 0.00135$).

\paragraph{Validation.}
The pipeline is validated in several ways (Appendix~\ref{app:analysis}).
The distribution of $Z$ over the scan is consistent with a standard normal distribution.
In mock data drawn from the background-only fits of all pointings, at $m=7.1$, $12.2$ and $20\keV$, $Z$ has a mean between $-0.13$ and $0.03$ and a standard deviation of $0.9$--$1.0$, and an injected signal is recovered without bias ($\widehat{q\Gamma}/q\Gamma_{\rm true}=1.00$--$1.02$ with errors of $0.02$), with the $95\%$ limit above the true value in $95$--$96\%$ of the realizations.
The energy scale agrees with the Fe~K lines of the GC spectra to $0.3\eV$, and the normalization of the response with an independent estimate to within the expected difference.
Applied to the public Centaurus data with the halo model and the limit criterion of Ref.~\cite{Yin:2025xad}, which analysed these data before their public release, the pipeline gives limits on $\gagg$ whose ratio to the published ones falls from $3.3$ at $m\simeq4\keV$ to $0.6$ at $m\simeq15\keV$.
At all masses this ratio follows $(K/\mathcal{T}_{\rm GV})^{1/2}$ to within $10$--$20\%$, where $\mathcal{T}_{\rm GV}$ is the transmission of the closed gate valve at the line energy ($1\%$ at $1.9\keV$, $25\%$ at $3\keV$ and $63\%$ at $6\keV$) and $K=0.28$ is a constant: Ref.~\cite{Yin:2025xad} used the effective area for an open gate valve, which makes its limits too strong at $m\lesssim6\keV$.

We use our analysis for all comparisons.
The analysis is not blind, but its choices (masks, windows, polynomial orders and the treatment of the look-elsewhere effect) were fixed from line lists, simulations and the tests above, not from the significance at particular masses; the largest excess (Sec.~\ref{sec:results}) was present at the same mass and with the same local significance before Galactic absorption was included and the halo model was changed.

\paragraph{Xtend.}
The Xtend CCD camera~\cite{Uchida:2025wfx} observes simultaneously with a $38'\times38'$ field but a resolution of $\sim170\eV$, so that the double narrow line is not resolved.
For 204 pointings ($25.0\Ms$) we extract the outer-field spectrum, excluding the target (radius $\geq6'$), point sources and the regions illuminated by the calibration sources, and fit all pointings jointly for line energies of $2.4$--$8.4\keV$ in windows of $\pm0.6\keV$.
The NXB has a common shape, free in each channel and normalized in each pointing by its $13$--$20\keV$ counts (Appendix~\ref{app:xtend}); the sky continuum of each pointing is a quadratic function plus an offset; astrophysical lines are included where expected, and the calibration-source and Ni~K lines are free.
Injected signals are recovered to within $6\%$ and the significances follow a standard normal distribution; we inflate the errors by the local root-mean-square of $Z$ (of either sign, over $\pm0.12\keV$ in line energy) where it exceeds unity.
The Xtend likelihood, approximately Gaussian in $q\Gamma$, is added to the Resolve $\Delta C$. Only the Milky-Way line enters the Xtend signal, and limits are quoted only at the masses where the Resolve likelihood is defined.

\section{Results}
\label{sec:results}

\begin{figure}[tbp]
\centering
\includegraphics[width=\textwidth]{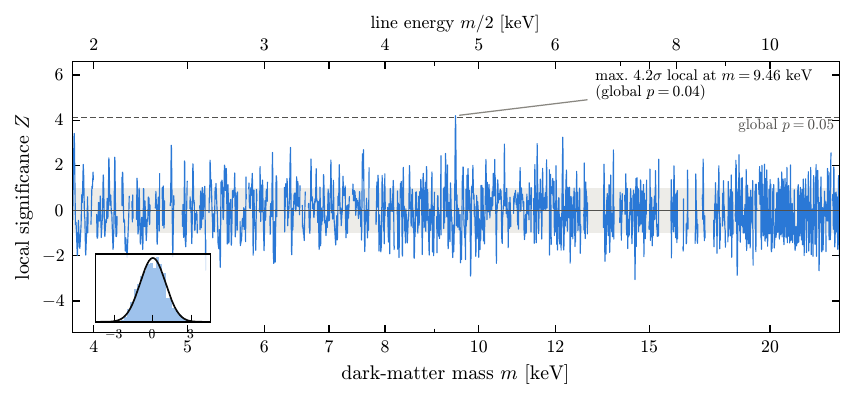}
\caption{Local significance of a decay line versus the dark matter mass (bottom) and the line energy (top) for all 211 Resolve pointings. The grey band marks $|Z|<1$ and the dashed line a global $p$-value of $0.05$; gaps are masses masked in most pointings. The inset compares the distribution of $Z$ with a standard normal distribution.}
\label{fig:significance}
\end{figure}

\paragraph{No evidence for a decay line.}
Fig.~\ref{fig:significance} shows the local significance as a function of $m$; its distribution has a mean of $-0.02$ and a standard deviation of $1.00$, consistent with noise.
The largest excess is $Z=4.2$ at $m=9.46\keV$ (line energy $4.730\keV$), with a global $p$-value of $0.04$. When the polynomial order is raised by one, the windows are made $0.75$ or $1.5$ times as wide, the line is given the instrumental width or only the Milky-Way line is used, it is $3.6$--$4.3\sigma$. However, Xtend shows no excess there ($Z=-0.3$), and with Xtend its local significance falls to $3.2\sigma$; the largest excess of Resolve and Xtend together, $3.4\sigma$ at $m=3.82\keV$, has $p_{\rm global}=0.52$.

It is present in all groups of pointings: the GC pointings give $Z=2.6$ (with a positive best fit in 10 of the 13), the cluster pointings $Z=2.0$ and the others $Z=2.8$, consistent with a common signal ($p=0.7$).
Its best-fit coupling, $\gagg\simeq4.0\times10^{-18}\GeVinv$, is five times the strongest existing limit at this mass (see below), so that a decay line of this strength is excluded. The line energy lies between the intercombination lines of Ti~XXI at $4.727$ and $4.734\keV$, whose equivalent widths stay below the threshold of our line list ($0.3\eV$), and $5\eV$ above a Ca~XVIII satellite line at $4.725\keV$ (equivalent width up to $0.7\eV$), which is detected, and thus masked, in only one pointing; the Ti~XXI resonance line at $4.750\keV$, which is stronger in a thermal plasma, shows no excess ($Z=0.3$).
Excluding the 14 pointings in the GC region, $|l|<10^\circ$ and $|b|<5^\circ$, the largest excess is $3.3\sigma$ at $9.46\keV$ ($p_{\rm global}=0.59$), the same excess; for the 84 cluster pointings alone it is $3.5\sigma$ at $5.48\keV$ ($p_{\rm global}=0.34$); and Xtend alone shows no excess above $1.9\sigma$.
There is thus no evidence for a decay line in the public XRISM data.

\begin{figure}[tbp]
\centering
\includegraphics[width=\textwidth]{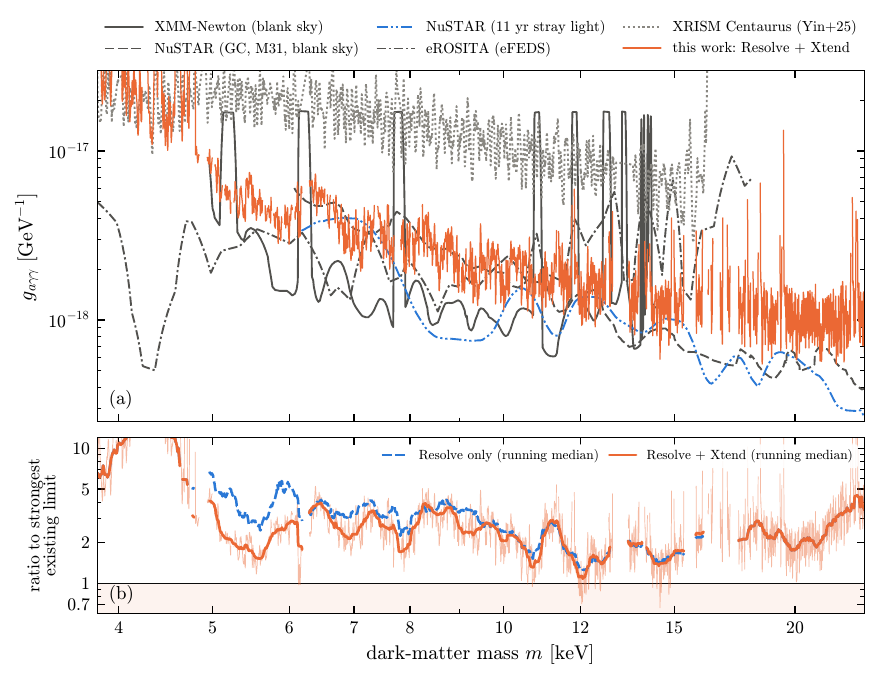}
\caption{(a) Upper limit ($95\%$ CL) on the ALP--photon coupling from Resolve and Xtend (orange), compared with the existing X-ray limits (one-sided $95\%$) of XMM-Newton~\cite{Foster:2021ngm}, NuSTAR~\cite{Perez:2016tcq,Ng:2019gch,Roach:2022lgo,Krivonos:2024yvm} and eROSITA~\cite{Fong:2024qeq}, rescaled to our halo model (Appendix~\ref{app:combination}), and with the XRISM Centaurus limit of Ref.~\cite{Yin:2025xad} (its Fig.~9, left) as published, which is too strong at $m\lesssim6\keV$ because it used the effective area for an open gate valve (Sec.~\ref{sec:analysis}). (b) Ratio of our limit to the strongest of the existing limits: Resolve only (blue, running median) and Resolve and Xtend (orange; thin: raw, thick: running median).}
\label{fig:limits_g}
\end{figure}

\begin{figure}[tbp]
\centering
\includegraphics[width=0.72\textwidth]{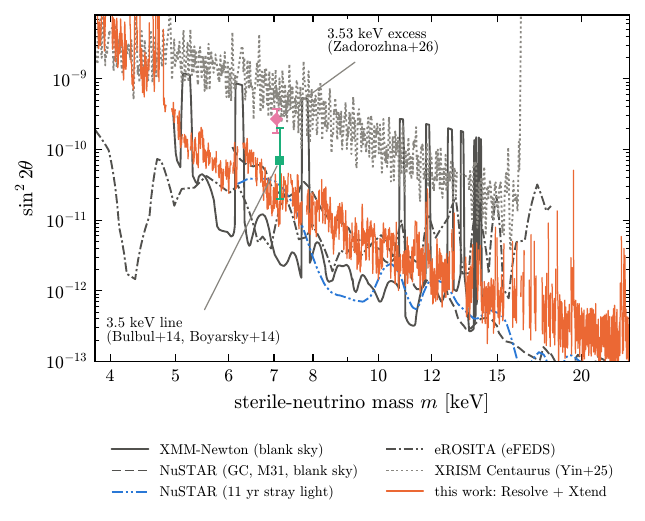}
\caption{Upper limit ($95\%$ CL) on the sterile neutrino mixing angle from Resolve and Xtend (orange), compared with the limits of Fig.~\ref{fig:limits_g} converted to $\sinth$. The square with the bar shows the strength reported for the $3.5\keV$ line, $\sinth\simeq7\times10^{-11}$~\cite{Bulbul:2014sua} with the range of Ref.~\cite{Boyarsky:2014jta}, and the diamond the best fit of the $3.53\keV$ residual of Ref.~\cite{Zadorozhna:2026cxk}, whose halo model coincides with ours.}
\label{fig:limits_s22}
\end{figure}

\paragraph{Limits.}
Fig.~\ref{fig:limits_g} shows our $95\%$ limit on $\gagg$ from Resolve and Xtend.
In medians over $1\keV$ bins (Appendix~\ref{app:tables}), $\gagg<3.5$, $2.2$, $1.6$, $1.4$ and $1.1\times10^{-18}\GeVinv$ at $m=7$, $10$, $12$, $16$ and $20\keV$, and $\sinth<2.6\times10^{-11}$, $5.4\times10^{-12}$, $2.0\times10^{-12}$, $8.1\times10^{-13}$ and $3.3\times10^{-13}$ (Fig.~\ref{fig:limits_s22}); the corresponding lifetime limits are $(q\Gamma)^{-1}>(1.6$--$5.2)\times10^{20}\,$yr.
The full archive improves on the Centaurus pointing alone, analysed in the same way, by a factor of $3.3$ in $\gagg$~\cite{Yin:2025xad}, and Xtend improves the Resolve limits by $15\%$ (by a factor of $1.7$ at $m=4.8$--$6\keV$).
Galactic absorption, included throughout, weakens the final limits by $10$--$20\%$ at $m=5$--$10\keV$.

We compare with the existing X-ray limits, which are all one-sided $95\%$ limits: XMM-Newton~\cite{Foster:2021ngm}, NuSTAR~\cite{Perez:2016tcq,Ng:2019gch,Roach:2022lgo} and eROSITA~\cite{Fong:2024qeq}, as compiled in the AxionLimits database,\footnote{C.~O'Hare, \url{https://cajohare.github.io/AxionLimits/}, \href{https://doi.org/10.5281/zenodo.3932430}{doi:10.5281/zenodo.3932430}; version of January 2026.} and the NuSTAR limit from 11 years of stray-light data~\cite{Krivonos:2024yvm}, which we read from the figure of that reference.
Since these analyses assume different halo models, we rescale each of them to our halo model with the ratio of the columns over its sky region (factors of $0.78$--$1.03$ in $\gagg$; Appendix~\ref{app:combination}), and we refer to their envelope as the existing limits.
Our limits are a factor of $2.5$ above them in the median over all masses, and $2.1$ at $m=8$--$16\keV$; they are below them at $1.5\%$ of the masses, in narrow intervals around $m\simeq6.15$, $10.6$--$10.7$, $11.9$--$12.6$ and $14.3$--$14.9\keV$, where our data fluctuate downward or not at all (at $11.9$--$12.6\keV$, next to the local excess of $Z=3.2$ at $12.21\keV$, with $Z=-2.1$ to $0.0$).
The limits expected without a signal lie above the existing ones at all masses, by at least a factor of $1.16$ at $m\simeq12\keV$; if our limits are not allowed below the $-1\sigma$ band of the expected limit~\cite{Cowan:2011an}, they are below the existing ones at $0.7\%$ of the masses.
That the expected limits come this close to the existing ones is notable for an archive taken for other purposes with a FoV of $3'\times3'$.
Two recent analyses are not part of this comparison: Ref.~\cite{Jeesun:2026ryo} derives limits on ALPs from the same NuSTAR stray-light data with a signal-to-noise criterion, and we use instead the limit of Ref.~\cite{Krivonos:2024yvm}, which is obtained from a fit to the spectra; the limits from the eROSITA observations of the Large Magellanic Cloud~\cite{TerolCalvo:2026nlr}, which are strong at $m<5\keV$, are not available in tabulated form.

\paragraph{Magellanic Clouds.}
Twelve pointings ($2.2\Ms$) are directed toward the LMC and SMC, whose own dark matter~\cite{Regis:2021glv,DeLeo:2023iiy} increases the column by factors of $1.2$--$2.6$ and, with systemic velocities within about $80\,{\rm km\,s^{-1}}$ of that of the Milky-Way halo, adds to the Milky-Way line (see Ref.~\cite{TerolCalvo:2026nlr} for a dedicated search with eROSITA).
Including it lowers the limits on $\gagg$ from these pointings by $26\%$ but those from all pointings by only $2\%$; our main results do not include it.
With it, the largest excess in these pointings is $3.0\sigma$ (local) at $m=15.3\keV$.

\begin{figure}[tbp]
\centering
\includegraphics[width=\textwidth]{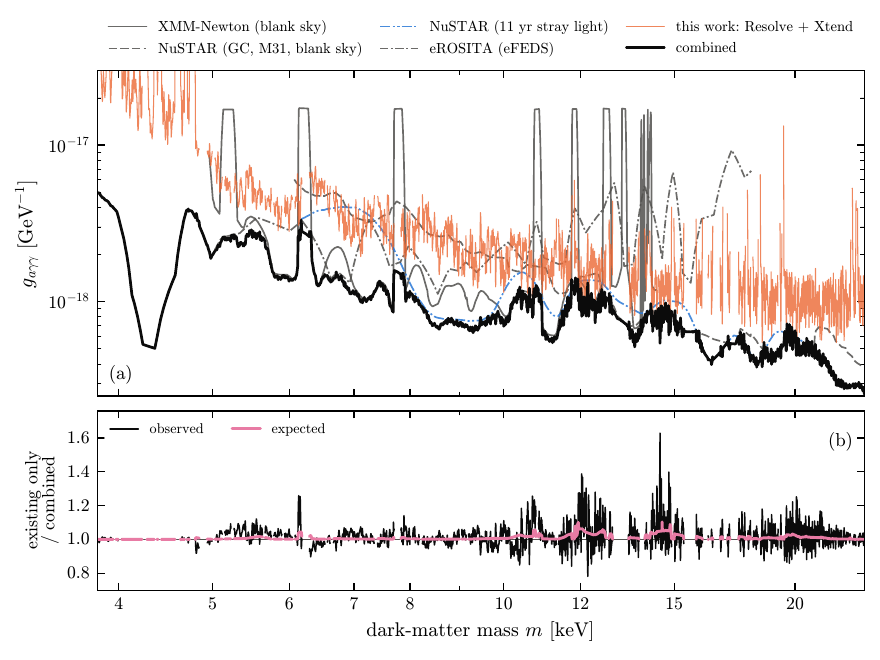}
\caption{Combination with the existing limits on our halo model (Appendix~\ref{app:combination}); all limits are one-sided $95\%$ limits. (a) Existing limits~\cite{Foster:2021ngm,Perez:2016tcq,Ng:2019gch,Roach:2022lgo,Krivonos:2024yvm,Fong:2024qeq} (grey and blue), this work (orange) and the combined limit (black). (b) Improvement due to the XRISM data: observed, with our full likelihood (black), and expected without a signal, with all likelihoods approximated by Gaussians centred at zero (pink).}
\label{fig:combined}
\end{figure}

\paragraph{Combination with existing limits.}
The XRISM data are independent of those of XMM-Newton, NuSTAR and eROSITA, so that the limits can be combined once they refer to the same halo model; the columns of the published halo models over the respective sky regions differ from ours by factors of $0.61$--$1.06$.
With all limits on our halo model (Appendix~\ref{app:combination}), the XRISM data lower the combined limit on $\gagg$ by at most $10\%$ at the sensitivity expected without a signal, at $m\simeq14.6\keV$ (Fig.~\ref{fig:combined}(b)).
With the actual data the change is larger in both directions: the combined limit is lower by up to a factor of $1.6$ at $m=14.5\keV$, where our data fluctuate downward ($Z=-3.0$), and weaker than that of the existing analyses alone by up to a factor of $1.28$ at the masses of our upward fluctuations, notably $12.2\keV$.
These numbers rest on a Gaussian approximation of the likelihoods of the existing analyses.

\begin{figure}[tbp]
\centering
\includegraphics[width=\textwidth]{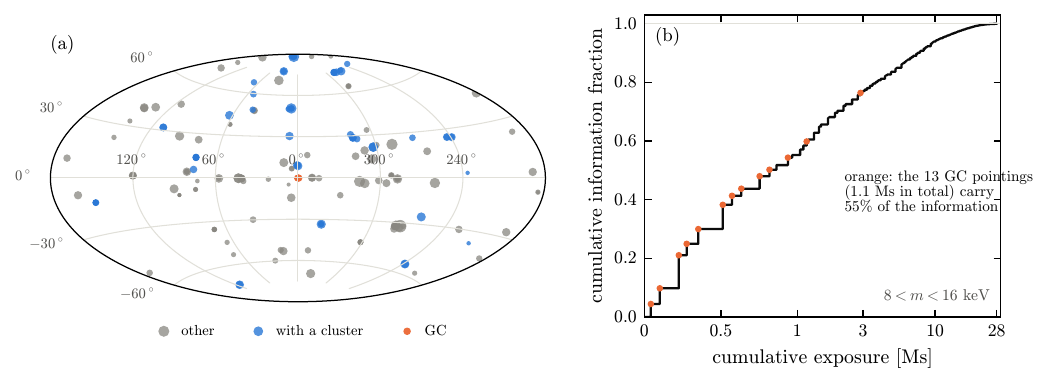}
\caption{(a) Resolve pointings in Galactic coordinates (Hammer--Aitoff projection; marker area proportional to exposure). (b) Cumulative fraction of the Fisher information at $8<m<16\keV$ versus cumulative exposure, with pointings ordered by information per unit exposure; orange dots mark the 13 GC pointings.}
\label{fig:sky}
\end{figure}

\paragraph{Where the sensitivity comes from.}
\label{sec:information}
The 13 GC pointings, $4\%$ of the exposure, carry $55\%$ of the Fisher information at $m=8$--$16\keV$ (Fig.~\ref{fig:sky}(b)), and the limits without the pointings near the GC are weaker by a factor of $1.2$ in $\gagg$.
This follows from the Fisher information of a narrow line on a dominant background,
\begin{equation}
\mathcal{F}\propto\frac{T\,A^2\,D^2}{B\,\sigma_E},
\label{eq:fom}
\end{equation}
where $B$ is the background per unit energy and $\sigma_E$ the line width: toward the GC, $D$ is $10$--$16$ times larger than at high latitudes, which more than compensates for a background that is $5$--$30$ times higher.
In information at $m=8$--$16\keV$, the whole archive is equivalent to $1.9\Ms$ of GC pointings.
The cluster lines carry $8\%$ of the information of the archive, and about half of that of the 84 cluster pointings; including them strengthens the limit on $\gagg$ by $2\%$.
In the present archive the limits are thus set by the Milky-Way line, and the role of the cluster line is to test a candidate: a decay signal seen in the Milky-Way frame must reappear at the cluster redshifts with the predicted flux.

\paragraph{The $3.5\keV$ line.}
The line of Refs.~\cite{Bulbul:2014sua,Boyarsky:2014jta} corresponds to $\sinth\simeq7\times10^{-11}$ for $m=7.1\keV$~\cite{Bulbul:2014sua}, within a range of $(2$--$20)\times10^{-11}$~\cite{Boyarsky:2014jta}, and the reported line energies lie between $3.51$ and $3.57\keV$ with uncertainties of $10$--$30\eV$~\cite{Bulbul:2014sua,Boyarsky:2014jta,Boyarsky:2014ska,Cappelluti:2017ywp}.
Our $1\sigma$ sensitivity at these energies is $\sinth\simeq(2.1$--$2.5)\times10^{-11}$ with Resolve and $2.8\times10^{-11}$ with Xtend, so that a line of the reported strength is expected at $2.9$--$3.3\sigma$ ($3.0\pm1.1$ in the mock data of Appendix~\ref{app:analysis}) with Resolve and at $3.8$--$4.2\sigma$ with both: the archive has just reached the sensitivity needed to test it, and uses the Milky-Way line in pointings all over the sky, of which the GC pointings carry less than half of the information at this energy.
Resolve separates a decay line at $3.516\keV$ from the K~XVIII w line and the Cl~XVII Ly$\beta$ lines, $5.6$ and $7$--$8\eV$ below it, and its result depends on the energy (Fig.~\ref{fig:z26}(a)).
At $E=3.544$--$3.58\keV$ there is no excess ($-1.6<Z<0.7$), and the reported strength is disfavoured at $2.3$--$4.9\sigma$ (median $3.9\sigma$; $2.8\sigma$ without the GC region).
Our $95\%$ limits there, $\sinth<(1.1$--$5.4)\times10^{-11}$, are partly below the expected limit of $(3.4$--$3.7)\times10^{-11}$ because the data fluctuate downward; if they are not allowed below the $-1\sigma$ band of the expected limit~\cite{Cowan:2011an}, they are at least $1.9\times10^{-11}$, which does not change this conclusion.
At $E=3.516\keV$ we find the largest excess of the range $3.47$--$3.58\keV$, $Z=2.2$, with $\sinth=(6.0\pm2.7)\times10^{-11}$, equal to the reported strength within the errors.
Its energy agrees, within their uncertainties of about $20\eV$, with the energies found with XMM-Newton in M31 and the Perseus cluster~\cite{Boyarsky:2014jta} and with Chandra in deep fields~\cite{Cappelluti:2017ywp}; but an excess of this size somewhere within the range of the reported energies is not unusual, and its global $p$-value within $3.47$--$3.58\keV$ is $0.42$.
It comes from the GC pointings ($Z=2.1$), the cluster pointings ($1.0$) and the other pointings ($0.5$, and $1.5$ at $3.514\keV$), and not from the pointings of Ref.~\cite{Zadorozhna:2026cxk} ($Z=-0.6$ for the 25 common pointings used at this energy).
The excess is $5.6\eV$ above the K~XVIII resonance line ($3.5105\keV$), at which there is no significant excess ($Z=0.6$), and no other line of our list lies within $15\eV$; the offset is several times the uncertainty of the energy scale, about $1\eV$ at these energies~\cite{XRISM:2024dco,XRISM:2025lzv}.
The K~XVIII line, whose equivalent width stays below $3\eV$, would be masked where it is detected above $3\sigma$, which is the case in none of the pointings; the pointings not used at $3.516\keV$ ($38$, and $30$ at $3.5105\keV$) are mostly cluster pointings in which the line of the cluster or of the Milky Way falls on a strong line at $z=0$ or at the redshift of the cluster.

If the K~XVIII and Cl~XVII lines are modelled in all pointings, as in most analyses of this line, the significance at $3.516\keV$ is $2.1$ ($1.5$--$2.3$ with variations of the modelled lines) with Resolve and $0.7$ with Xtend, and the reported strength is disfavoured by $3.1\sigma$ there (Appendix~\ref{app:kxviii}).
Xtend, which has a comparable sensitivity at this energy but does not resolve the line from the K~XVIII and Cl~XVII lines, shows a deficit at $3.5\keV$ ($Z\simeq-1.5$ to $-1.2$); with Xtend the significance at $3.516\keV$ falls to $0.7\sigma$, and the reported strength is disfavoured by at least $2.9\sigma$ at every energy in $3.51$--$3.58\keV$ ($2.9\sigma$ at $3.516\keV$ and a median of $4.7\sigma$).
The reported strength is thus excluded at $3.54$--$3.58\keV$ by Resolve alone as well as with Xtend, whereas at $3.51$--$3.52\keV$ Resolve alone neither confirms nor excludes it and the exclusion rests on Xtend.
A dark matter interpretation of the Resolve excess would, moreover, be in conflict with the limits from observations of the Milky-Way halo with Chandra~\cite{Sicilian:2020glg} and XMM-Newton~\cite{Dessert:2018qih,Foster:2021ngm}, which lie factors of about $3$ and more than $10$ below the reported strength (see, however, the comments on Ref.~\cite{Dessert:2018qih} in Refs.~\cite{Abazajian:2020unr,Boyarsky:2020hqb}).
The cluster pointings alone, with a $1\sigma$ sensitivity of about $6\times10^{-11}$, cannot test it, in line with the stacked-cluster analysis of Ref.~\cite{XRISM:2025lzv}.
A $1\Ms$ observation of the dark window would test it at more than $4\sigma$ (Sec.~\ref{sec:future}).
Applying the stacking method of Ref.~\cite{Zadorozhna:2026cxk} to our spectra of the 38 common pointings, we confirm their $3.531\keV$ residual at a local significance of $2.15\sigma$. Under the same Milky-Way signal hypothesis and sky cut, the 153 pointings outside their sample disfavour a decay line whose strength is inferred from the Z26 excess counts using our response at $4.5\sigma$ (Appendix~\ref{app:z26}).

\section{Future sensitivity and the Milky-Way dark window}
\label{sec:future}

By Eq.~\eqref{eq:fom}, the information per unit exposure is proportional to $D^2/B$, which is small for most of the archive except the GC pointings.
Here we ask which field maximizes it and how far XRISM can go.

\begin{figure}[tbp]
\centering
\includegraphics[width=\textwidth]{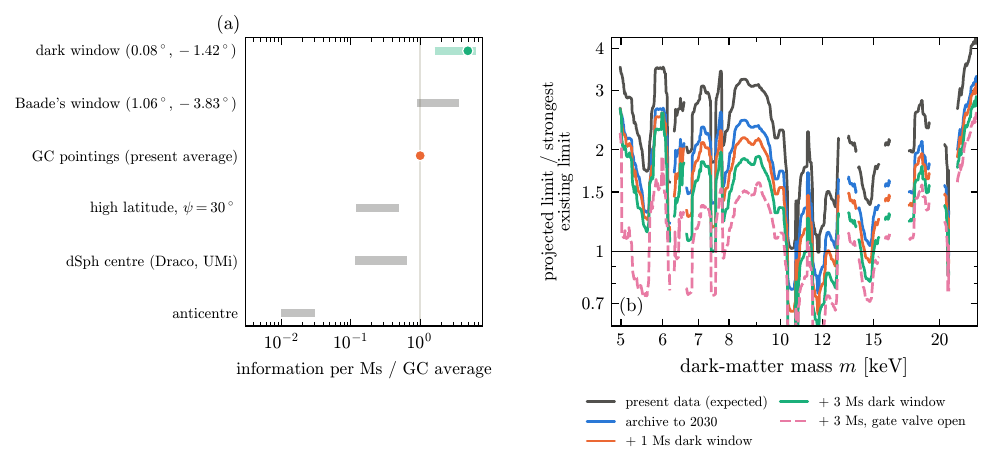}
\caption{(a) Information per unit exposure at $m=8$--$16\keV$ of candidate fields relative to the present GC pointings (orange); bars span backgrounds of $1$--$4$ times the faint-field level, and the dot for the dark window is our estimate from its measured surface brightness. (b) Projected $95\%$ limits on $\gagg$ (expected, running median) divided by the strongest existing limit, for the present data, the archive expected by 2030, the latter plus $1$ or $3\Ms$ on the dark window, and with the gate valve opened in mid-2027.}
\label{fig:future}
\end{figure}

\paragraph{Candidate fields.}
We scale the measured Fisher information with $D^2/B$, taking $B=f\,B_{\rm faint}$, where $B_{\rm faint}$ is the faint-field level of Fig.~\ref{fig:background} and $f\geq1$ accounts for the sky emission of the field (Fig.~\ref{fig:future}(a)).
The best field we find is the ``Limiting Window''~\cite{Berg:2009wh} at $(l,b)=(0.08^\circ,-1.42^\circ)$, a low-extinction field that Chandra observed for $1\Ms$ to resolve the Galactic ridge emission~\cite{Revnivtsev:2009cod}.
Hofmann and Wegg~\cite{Hofmann:2019ihc} already used these Chandra data to constrain the $3.5\keV$ line; here we evaluate the field for XRISM and for the whole mass range, and we call it the Milky-Way dark window.
Its dark matter column, $1.6\times10^{23}\Dunit$, is two thirds of that of the GC pointings.
Its surface brightness is $8.6\times10^{-11}\,{\rm erg\,s^{-1}\,cm^{-2}\,deg^{-2}}$ at $2$--$10\keV$~\cite{Revnivtsev:2009cod}, of which $1.5\times10^{-11}$ is the cosmic X-ray background that is already contained in $B_{\rm faint}$.
Folding the remainder through the Resolve response, for a power law of photon index $2$ absorbed by $N_{\rm H}\simeq7\times10^{21}\,{\rm cm^{-2}}$, we obtain $f=1.45$, $1.33$ and $1.20$ at $4$, $6$ and $8\keV$.
The information per unit exposure is then $4.5$ times that of the GC pointings at $m=8$--$16\keV$ ($1.6$--$6.5$ for an energy-independent $f=4$--$1$), so that \emph{$1\Ms$ there carries $2.5$ times the information of the present archive at $m=8$--$16\keV$}, and about twice over all masses.
Baade's window reaches $3.6$ times the GC value for $f=1$ ($0.9$ for $f=4$), blank fields at $\psi=30^\circ$ at most $0.5$ (cf.\ the forecasts of Refs.~\cite{Dessert:2023vyl,Lovell:2024qwb,Zhou:2024sto}), and the centres of dwarf spheroidals such as Draco and Ursa Minor $0.1$--$0.7$, although their narrow and shifted lines make them useful for confirming a signal~\cite{Zhou:2024sto}.

\paragraph{Projections.}
We project the expected limits by scaling the Fisher information of each pointing with exposure, without systematic uncertainties.
XRISM observes about $17\Ms$ per year: the 338 observations made before 12 November 2025, all of which are public, have a catalogued Resolve exposure of $35.7\Ms$ in $2.1$ years (master catalogue at HEASARC).
The 205 of them that pass our selection have an exposure of $27.8\Ms$ in the cleaned event files, i.e.\ $78\%$ of the catalogued exposure of all observations, or $13\Ms$ per year.
Applying this fraction to the observations made since then ($16.6\Ms$ until November 2026, mostly not yet public) and to those until March 2030, the archive then contains $86\Ms$ for the same mix of targets.
The gate valve is closed at the time of writing, and its beryllium window transmits $25$, $46$, $57$ and $63\%$ of the X-rays at $3$, $4$, $5$ and $6\keV$; if it is opened, the information increases by the inverse of this transmission, and by up to its square for the NXB-dominated dark window.
With the present mix of targets the limits improve only as $T^{-1/4}$: the 2030 archive brings the median ratio to the existing limits of Sec.~\ref{sec:results} from $2.02$ to $1.52$ at $m=8$--$16\keV$ (Table~\ref{tab:future}, Fig.~\ref{fig:future}(b)).
Adding $1$ ($3$)$\Ms$ on the dark window gives $1.37$ ($1.20$), with the projection below the existing limits at $19\%$ of all masses for $3\Ms$, compared with $1.40$ for the same exposure on GC fields; with an open gate valve, $3\Ms$ on the dark window reaches the existing limits at $m=8$--$16\keV$ (a ratio of $1.02$) and goes below them at a third of all masses.
These ratios include the NuSTAR stray-light limit~\cite{Krivonos:2024yvm}; relative to the other existing limits alone they are lower by $10$--$17\%$, e.g.\ $1.08$ and $0.91$ at $m=8$--$16\keV$ for $3\Ms$ on the dark window with the gate valve closed and open.

\begin{table}[tbp]
\centering
\begin{threeparttable}
\caption{Projected (expected) $95\%$ limits on $\gagg$ relative to the strongest existing limit of Sec.~\ref{sec:results}: median over masses and fraction of masses where the projection is below the existing limit.}
\label{tab:future}
\begin{tabular}{lccc}
\toprule
scenario & \multicolumn{2}{c}{median ratio} & below existing \\
 & all masses & $8$--$16\keV$ & (all masses) \\
\midrule
present data ($28\Ms$) & 2.58 & 2.02 & $2\%$ \\
archive until 2030 ($86\Ms$)\tnote{a} & 1.95 & 1.52 & $8\%$ \\
\quad $+\,1\Ms$ GC fields & 1.91 & 1.48 & $9\%$ \\
\quad $+\,3\Ms$ GC fields & 1.84 & 1.40 & $12\%$ \\
\quad $+\,1\Ms$ dark window & 1.78 & 1.37 & $12\%$ \\
\quad $+\,3\Ms$ dark window & 1.60 & 1.20 & $19\%$ \\
gate valve open from mid-2027\tnote{b} & 1.79 & 1.46 & $10\%$ \\
\quad $+\,3\Ms$ GC fields & 1.64 & 1.31 & $14\%$ \\
\quad $+\,1\Ms$ dark window & 1.43 & 1.22 & $26\%$ \\
\quad $+\,3\Ms$ dark window & 1.21 & 1.02 & $35\%$ \\
\bottomrule
\end{tabular}
\begin{tablenotes}\footnotesize
\item[a] Same mix of targets as the present archive, gate valve closed.
\item[b] Archive until 2030 with the data taken after mid-2027 through an open gate valve.
\end{tablenotes}
\end{threeparttable}
\end{table}

\paragraph{The $3.5\keV$ line.}
For a line of the reported strength, $\sinth=7\times10^{-11}$ at $m\simeq7.0$--$7.1\keV$ (Sec.~\ref{sec:results}), the expected significance is $2.9$--$3.3\sigma$ in the present archive ($3.8$--$4.2\sigma$ with Xtend) and $4.5$--$5.0\sigma$ in $1\Ms$ on the dark window alone ($7.7$--$8.7\sigma$ in $3\Ms$), with the gate valve closed.
For a cored halo with $r_c=1\,$kpc these numbers are reduced by a factor of $0.64$ for the dark window.
Such an observation could thus test the excess seen by Resolve at $3.516\keV$, provided that the K~XVIII w and Cl~XVII Ly$\beta$ lines of the Galactic ridge emission, $5.6$ and $7$--$8\eV$ below, are modelled (Appendix~\ref{app:kxviii}); the separation from w is about $1.2$ times the width (FWHM) of the line.

\paragraph{Robustness.}
The case does not rely on a cusp: for cored profiles with $r_c=1$ ($3$)\,kpc the column of the dark window decreases by a factor of $0.64$ ($0.40$) but that of the GC fields by $0.39$ ($0.24$), so the dark window becomes relatively more favourable, while the absolute reach in $\gagg$ weakens by $1.25$ ($1.57$).
The main uncertainty is the background: $f=2$ at all energies would reduce the information by a factor of $0.67$ relative to our estimate.
Stray light from the burster 1A~1742$-$294 at $1.15^\circ$ has to be estimated for the chosen roll angle: the effective area for stray light within the Resolve field of view is about $0.01\,{\rm cm^2}$ at $60'$, but it is given only at $1.5\keV$ and depends on the azimuth of the source,\footnote{XRISM Proposers' Observatory Guide, \url{https://heasarc.gsfc.nasa.gov/docs/xrism/proposals/POG/}, Sec.~4.2.5.} and transients in the GC region should be avoided when scheduling.
As the statistical errors shrink, weak atomic lines and gain uncertainties become important; the predicted energy and Doppler shift of the dark-window line, and the same mass in the GC and cluster pointings, then provide the test~\cite{Speckhard:2015eva,Yin:2025xad}.
A $1$--$3\Ms$ observation of the dark window, which would also serve studies of the Galactic bulge~\cite{Revnivtsev:2009cod}, is therefore the most efficient way to bring XRISM to the frontier of decaying dark matter searches at $m\simeq8$--$16\keV$.

\section{Conclusions}
\label{sec:conclusions}

We have searched for decaying dark matter in all public XRISM data, 211 Resolve and 204 Xtend pointings, with the double narrow-line method~\cite{Yin:2025xad}, in which the resolution of Resolve fixes the energy of the Milky-Way line in every pointing and the energy and flux of the cluster line where a cluster is in the field.
We find no evidence for a decay line at $m=3.8$--$23.6\keV$; the largest local excess, $4.2\sigma$ at $m=9.46\keV$, has a global $p$-value of $0.04$, is not seen by Xtend and is excluded as a decay line by the existing limits.
Our $95\%$ limits, $\gagg\lesssim(1.1$--$3.5)\times10^{-18}\GeVinv$ and $\sinth\lesssim3\times10^{-13}$--$3\times10^{-11}$ at $m=7$--$20\keV$, are within a factor of two to three of the limits of XMM-Newton, NuSTAR and eROSITA~\cite{Foster:2021ngm,Perez:2016tcq,Ng:2019gch,Roach:2022lgo,Krivonos:2024yvm,Fong:2024qeq} on the same halo model; the analyses of Refs.~\cite{Jeesun:2026ryo,TerolCalvo:2026nlr} remain to be included in such a comparison.
For the $3.5\keV$ line~\cite{Bulbul:2014sua,Boyarsky:2014jta}, the present data, including Xtend, exclude a line of the reported strength by $2.9\sigma$ or more at $3.51$--$3.58\keV$ in our standard analysis ($2.6\sigma$ or more if the K~XVIII and Cl~XVII lines are modelled); Resolve alone shows a local excess of $2.2\sigma$ with this strength at $3.516\keV$ ($p_{\rm global}=0.42$ within $3.47$--$3.58\keV$), which is not supported by Xtend and whose dark matter interpretation would be in conflict with existing limits from the Milky-Way halo~\cite{Dessert:2018qih,Sicilian:2020glg,Foster:2021ngm}.

The sensitivity of the archive comes mostly from the Milky-Way line in 13 GC pointings, as expected from the scaling of the information with $D^2/B$.
This singles out the low-extinction Limiting Window~\cite{Berg:2009wh,Revnivtsev:2009cod,Hofmann:2019ihc} as a Milky-Way dark window, where $1\Ms$ carries $2.5$ times the information of the present archive at $m=8$--$16\keV$. Added to the archive expected by 2030, $1$ ($3$)$\Ms$ there would bring XRISM to within a factor of $1.4$ ($1.2$) in $\gagg$ of the existing limits at these masses, and $3\Ms$ with an open gate valve to their level; $1\Ms$ alone would test a $3.5\keV$ line of the reported strength at $4.5$--$5\sigma$.
High-resolution spectroscopy can then test a candidate by its width, its Doppler pattern across the sky and its cluster counterparts~\cite{Speckhard:2015eva,Powell:2016zbo,Yin:2025xad}.
We provide our profile likelihoods as ancillary files for future combinations.

\section*{Acknowledgments}
W.Y.\ was supported by JSPS KAKENHI Grant Nos.\ 22K14029, 23K22486 and 26K00695, and by the Selective Research Fund and the Incentive Research Fund of Tokyo Metropolitan University.
Y.F.\ was supported by JSPS KAKENHI Grant Nos.\ JP23H04899 and JP25H00672.
This research has made use of data obtained from the XRISM satellite, a collaborative mission between JAXA and NASA with participation by ESA, and of data and software provided by the High Energy Astrophysics Science Archive Research Center (HEASARC).
The existing limits shown in our figures are taken from the AxionLimits compilation (C.~O'Hare, \url{https://cajohare.github.io/AxionLimits/}, \href{https://doi.org/10.5281/zenodo.3932430}{doi:10.5281/zenodo.3932430}).
We acknowledge the use of Claude (Anthropic) and ChatGPT (OpenAI), provided through their academic plans, for assistance with the analysis code and the preparation of this manuscript.

\appendix
\section{Details of the analysis}
\label{app:analysis}

This appendix describes the analysis step by step; Table~\ref{tab:analysis} summarizes the choices.
The list of pointings and all numerical settings are also given in the ancillary files.

\begin{table}[h]
\centering
\caption{Summary of the Resolve analysis.}
\label{tab:analysis}
\small
\begin{tabular}{>{\raggedright\arraybackslash}p{0.21\textwidth}>{\raggedright\arraybackslash}p{0.72\textwidth}}
\toprule
step & choice \\
\midrule
data & 211 public pointings, open filter, Hp events, Hp rate $<2\,{\rm s^{-1}}$, exposure $\geq5\,$ks ($28.1\Ms$) \\
response & effective area for a uniform surface brightness, gate valve closed; Gaussian core of the line spread function; Hp fraction of each pointing \\
signal & Milky-Way line (all pointings) and cluster line (84 pointings), with $D$ (Appendix~\ref{app:dfactors}), line energy and width fixed by the halo models; common free parameter $q\Gamma$ \\
absorption & density-weighted Galactic transmission of each line \\
masks & instrumental lines; strong atomic lines (always); weak atomic lines and unidentified features (if detected) \\
window & centred between the lines, total width $\max(5\Delta E,\,80\eV+\Delta E)$, within $1.85$--$12\keV$ \\
background & polynomial of order $0$--$3$ (by counts) times the effective area, free in each window \\
likelihood & Poisson, $0.5\eV$ channels; profile likelihood on a grid of $q\Gamma$, summed over pointings \\
significance, limit & $Z={\rm sign}(\widehat{q\Gamma})\sqrt{-\min\Delta C}$; one-sided $95\%$ limit at $\Delta C=2.71$ above the minimum at $q\Gamma\geq0$ \\
global $p$-value & Monte Carlo of correlated Gaussian $Z(m)$ on the mass grid \\
mass grid & $m=3.8$--$23.6\keV$, $\Delta\ln m=5\times10^{-4}$ ($3653$ masses) \\
\bottomrule
\end{tabular}
\end{table}

\paragraph{Data reduction and selection.}
We start from the cleaned event files of the public archive, produced by the XRISM pipeline~\cite{Doyle:2022iuh}, and apply the additional screening recommended for Resolve (rise-time cut and event-type selection, and removal of the events flagged in STATUS[4] as coincident with events in other pixels)~\cite{XRISM:2024dco}.\footnote{XRISM ABC guide, \url{https://heasarc.gsfc.nasa.gov/docs/xrism/analysis/abc_guide/}.}
We keep the high-resolution primary (Hp) events of the active pixels: the calibration pixel (12) and pixel~27, which shows frequent gain jumps~\cite{XRISM:2025lzv}, are always excluded, and pixel~7 during its noisy period in mid-2025, which leaves 34 pixels (33 in 17 pointings).
Of the 311 observations taken with the open filter, we discard 81 that are bright (an Hp rate above $2\,{\rm s^{-1}}$ at $2$--$10\keV$, where the grade branching and the energy scale depend on the count rate~\cite{Mizumoto:2025cfk}, or event files too large for our bulk processing), 15 with less than $5\,$ks and 4 without standard products.
For each remaining pointing we store the Hp spectrum of the whole array in $0.5\eV$ channels, the fraction $f_{\rm Hp}$ of Hp events among the Hp, Mp, Ms and Lp events (the low-resolution secondary events, which are dominated by false events~\cite{XRISM:2024dco}, are not counted), the active pixels, the roll angle and the observation time.

\paragraph{Response and normalization.}
The Milky-Way signal has a nearly uniform surface brightness over the $3'\times3'$ FoV.
We therefore compute the auxiliary response file with \texttt{xaarfgen} for a disk of uniform surface brightness and radius $10'$, which refers to the flux of the whole disk, and convert it to the effective area for a uniform surface brightness,
\begin{equation}
A(E)={\rm ARF}_{\rm disk}(E)\,\frac{\Omega_{\rm disk}}{\Omega_{34}},
\label{eq:area}
\end{equation}
where $\Omega_{\rm disk}=\pi(10')^2$ and $\Omega_{34}=7.5\times10^{-7}\,{\rm sr}$ is the solid angle of the 34 active pixels of the reference observation ($\Omega_{\rm disk}/\Omega_{34}=35.4$).
This gives $A=64$, $99$, $130$, $173$, $194$, $189$, $155$ and $85\,{\rm cm^2}$ at $E=3$, $3.5$, $4$, $5$, $6$, $7$, $8$ and $10\keV$ with the gate valve closed.
A line of surface brightness $I$ then gives $I\,A\,\Omega_i\,T_i\,f_{{\rm Hp},i}\,c(E)$ counts, with $\Omega_i$ the solid angle of the active pixels of pointing $i$ and $c(E)=0.994$--$0.999$ the fraction of the line spread function within $\pm15\eV$ of the line; for example, $I=1\,{\rm photon\,cm^{-2}\,s^{-1}\,sr^{-1}}$ at $6\keV$ gives $15$ counts in $100\,$ks.
In Eq.~\eqref{eq:counts}, $I\,\Omega_i$ is written as $q\Gamma D/(4\pi m)$.
The response for the NFW surface brightness of the Centaurus cluster agrees with Eq.~\eqref{eq:area} to $1\%$ at $4$--$12\keV$.
For the cluster lines we integrate the NFW column over the pixels of each pointing and use the same response. For a peaked profile, the point spread function scatters more photons out of the array than into it; for a King-profile point spread function with a half-power diameter of $1.3'$, this overestimates the cluster line by about $1\%$ in the median cluster pointing and by $12$--$15\%$ in the central pointings of the most compact clusters (A1413, A1914, A2034 and A2163, with $r_s\simeq4'$), which changes our limits by less than $0.5\%$.
As in Ref.~\cite{XRISM:2025lzv}, we use the Gaussian core of the line spread function, from the redistribution matrix computed without the Ls events (\texttt{rslmkrmf}); unlike that analysis, we take from it only the width of the core, $\sigma_{\rm inst}=1.7$--$2.4\eV$ over $2$--$12\keV$, and $c(E)$, and not its normalization, so that the Hp fraction enters only once, through $f_{{\rm Hp},i}$.

\paragraph{Signal templates.}
For every pointing and mass the template is the sum of the Milky-Way line and, if a cluster is in the field, the cluster line (Sec.~\ref{sec:signal}).
The Milky-Way column is integrated along the line of sight to $1\,$Mpc in the pointing direction; the cluster column is integrated over the active pixels (16 sub-pixels each, with the roll angle of the observation) for the offset of the pointing from the cluster centre, and along the line of sight to $30\,r_s$.
The line profiles are mixtures of Gaussians that represent the distribution of the Jeans velocity dispersion along the line of sight, convolved with the Gaussian core of the instrument and integrated over each channel.
The Milky-Way line is centred at $(m/2)(1-v_r/c)$, where $v_r$ includes the projection of the solar velocity and the barycentric correction at the time of the observation.
The cluster line is centred at $(m/2)/(1+z)$, with the barycentric correction, has the width $(m/2)\,\sigma_v/[c\,(1+z)]$, and its photon flux includes the factor $(1+z)^{-3}$ of Eq.~\eqref{eq:fluxcl}, which is $0.89$ for the median cluster pointing ($z=0.039$) and $0.57$ at the largest redshift, $z=0.20$.
Each line is multiplied by its Galactic transmission (Sec.~\ref{sec:analysis}).

\paragraph{Masks.}
We do not model lines of instrumental or atomic origin but remove the corresponding channels in each pointing:
(i) the instrumental lines of the non-X-ray background (Si, Cr, Mn, Fe, Ni and Cu K, Au M and L), within $\pm10\eV$, and $\pm25\eV$ for the broad Au~L lines;
(ii) the $192$ atomic lines of AtomDB~\cite{Smith:2001he,Foster:2012hy} and fluorescence lines whose equivalent width reaches $3\eV$ for some temperature of a plasma in collisional ionization equilibrium ($0.3$--$10\keV$) (AtomDB 3.1.3, solar abundances, equivalent width relative to the continuum and pseudo-continuum of the plasma; the fluorescence lines are the 16 neutral K$\alpha$ and K$\beta$ lines of Si to Zn), always, at $z=0$ and at the redshift of the cluster, within $\pm3\sigma$ of their width (instrument plus $300\,{\rm km\,s^{-1}}$; at least $\pm4\eV$);
(iii) the other $506$ lines with an equivalent width above $0.3\eV$, with the same width, if the line is detected above $3\sigma$ in that pointing: a quadratic continuum times the effective area and the line are fitted together by Poisson likelihood within $\pm60\eV$, without the channels masked by (i) and (ii); $163$ such lines are detected, in $54$ pointings; and
(iv) any feature above $6\sigma$ in a matched filter of $2.5$ or $8\eV$ width.
The line list and the masked channels of every pointing are given in the ancillary files.
Masks (iii) and (iv) depend on the data.
They cannot remove a decay signal of the size probed here, which is far below $3\sigma$ in any single pointing, but a decay line that coincides with a weak atomic line would be attributed to the latter in the pointings where that line is detected.
A mass is not used for a pointing if the centre of one of its lines is masked, if fewer than 40 channels of the window remain, or if the window is not contained in $1.85$--$12\keV$.
The median masked fraction of the $2$--$10\keV$ band is $33\%$, and at least one pointing is used at $78\%$ of the masses.

\paragraph{Background model and likelihood.}
The window of a pointing is centred between its two lines and has the total width $\max(5\Delta E,\,80\eV+\Delta E)$, with $\Delta E$ the separation of the lines ($\Delta E=0$ without a cluster).
The background in the window is a polynomial in energy, multiplied by the relative effective area so that the edges of the response are followed; its order is $0$, $1$, $2$ or $3$ for fewer than $30$, $150$, $600$ or more counts in the window, and all coefficients are free.
With the expected counts $\mu_i(E)$ of Eq.~\eqref{eq:counts} and the observed counts $n_i(E)$, the statistic is $C_i=2\sum_E[\mu_i-n_i+n_i\ln(n_i/\mu_i)]$~\cite{Cash:1979vz}.
For windows with fewer than $3000$ counts we minimize $C_i$ over the background coefficients at each of 13 values of $q\Gamma$, between $-1.9$ and $+10$ times the expected error of the joint fit, which gives the profile likelihood $C_i(q\Gamma)$; values of $q\Gamma<0$ for which the model becomes negative in some channel are excluded.
For windows with more counts we use the quadratic expansion of the profile likelihood around $q\Gamma=0$.
The joint statistic is $\Delta C(q\Gamma)=\sum_i[C_i(q\Gamma)-C_i(0)]$, interpolated by a cubic spline.
Its minimum defines $\widehat{q\Gamma}$ and $Z={\rm sign}(\widehat{q\Gamma})\sqrt{-\min\Delta C}$, and the one-sided $95\%$ upper limit is the value at which $\Delta C$ exceeds its minimum over $q\Gamma\geq0$ by $2.71$~\cite{Wilks:1938dza,Chernoff:1954eli,Cowan:2010js}.
The Xtend likelihood, a parabola in $q\Gamma$, is added where it is available; limits are quoted only at masses where the Resolve likelihood is defined, i.e.\ we do not quote limits from Xtend alone at the masked masses.

\paragraph{Global significance.}
The scan has $2846$ masses with a defined $Z$, and neighbouring masses are correlated (the correlation of $Z$ at adjacent masses is $0.71$).
We obtain the global $p$-value of the largest excess by Monte Carlo: Gaussian sequences with the autocorrelation function measured from $Z(m)$ are generated on the same grid, and $p_{\rm global}$ is the fraction of sequences whose maximum exceeds the observed one.
For all Resolve pointings ($Z_{\max}=4.20$) this gives $p_{\rm global}=0.036$, which corresponds to about $2700$ effective trials; the first-upcrossing approximation for a correlated sequence gives the same value, the Bonferroni bound for $2846$ masses is $0.039$, and the upcrossing bound of Ref.~\cite{Gross:2010qma}, evaluated from the observed $Z(m)$, is $0.050$.
In these simulations, the largest local excess exceeds $4.1\sigma$ in $5\%$ of the sequences and $4.9\sigma$ in $0.135\%$; a local excess of $4.1\sigma$ thus has $p_{\rm global}=0.05$, and one of $4.9\sigma$ a global significance of $3\sigma$.
The same procedure is applied to each subset of pointings and to the combination with Xtend.
The simulation assumes Gaussian statistics; in the data, $Z(m)$ crosses the levels $2.5$, $3$ and $3.5$ upward $13$, $3$ and $1$ times, compared with $13.4$, $3.2$ and $0.6$ times expected.

\paragraph{Validation.}
(i) The distribution of $Z$ over the scan has a mean of $-0.02$ and a standard deviation of $1.00$, and in each of ten mass bands with equal numbers of masses the mean lies between $-0.18$ and $+0.11$ and the standard deviation between $0.88$ and $1.08$.
(ii) In mock data in which the counts of every window are redrawn from the background-only fit of that pointing, the joint fit at $m=7.1$, $12.2$ and $20.0\keV$ gives $Z$ with means of $+0.03$, $-0.01$ and $-0.13$ and standard deviations of $0.88$, $0.99$ and $1.04$ ($300$ realizations each).
When a decay signal with an expected significance of about $3\sigma$ is added, it is recovered with $\widehat{q\Gamma}/q\Gamma_{\rm true}=1.02\pm0.02$, $1.00\pm0.02$ and $1.01\pm0.02$, and the $95\%$ limit lies above the true value in $96\%$, $95\%$ and $95\%$ of the realizations, with a statistical uncertainty of $1.3\%$ each; for $\sinth=7\times10^{-11}$ at $m=7.1\keV$, $Z=3.0\pm1.1$.
Mock tests of individual pointings with $4$ to $1900$ counts per window give ratios between $0.92$ and $1.05$.
(iii) Signals injected into the real data, with the data-dependent masks rebuilt, are recovered with $\widehat{q\Gamma}$ increasing by $0.95\pm0.03$ times the injected signal (six masses, expected significance $5\sigma$).
At $m=7.1\keV$, where the data fluctuate downward, the increase is $0.78\pm0.03$ and $0.92\pm0.02$ times the injected signal for $\sinth=7\times10^{-11}$ and $1.4\times10^{-10}$, i.e.\ $1.06\pm0.06$ between the two: the response is linear, and the deficit is that of the fit without injection, whose negative best fit is limited by the positivity of the model.
(iv) The energy scale is checked with the Fe~K$\alpha_1$ and Fe~XXV~w lines in the stacked spectrum of the GC pointings, whose centroids agree with the laboratory energies to $0.3\eV$; the systematic uncertainty of the energy scale in orbit is below $0.3\eV$ at $5.4$--$9\keV$ and about $1\eV$ at lower energies~\cite{XRISM:2024dco,XRISM:2025lzv}.
(v) Applied to the public data of the Centaurus cluster, the pipeline gives limits whose ratio to those of Ref.~\cite{Yin:2025xad} is explained by the effective area for an open gate valve used there and a mass-independent factor (Sec.~\ref{sec:analysis}).
The global $p$-values treat $Z(m)$ as a Gaussian sequence with the measured correlation; we have not checked this by running the whole scan on simulated data, with the masks rebuilt for each realization. The distribution of $Z$ in (i) and the numbers of upcrossings of $2.5$, $3$ and $3.5$ in the data, $13$, $3$ and $1$ compared with $13.4$, $3.2$ and $0.6$ expected for such a sequence, support this treatment.

\paragraph{Xtend.}
For each of the 204 pointings with Xtend data ($25.0\Ms$) we extract the spectrum of the outer field: the imaging area without the two strips illuminated by the calibration sources, the target (a circle of radius $6'$ or more, adapted to its extent) and point sources detected above $5\sigma$ at $2$--$8\keV$.
The response is computed for a uniform disk of radius $28'$, and the Milky-Way column is averaged over the region; the cluster halos are not included in the Xtend signal.
For each line energy $E_0=m/2$ between $2.4$ and $8.4\keV$ all pointings are fitted jointly in the window $E_0\pm0.6\keV$ with the model
\begin{equation}
\mu_{jc}=a_j N_c+\sum_{p}b_{jp}K_{jpc}+f_j+\sum_l c_{jl}L_{jlc}+q\Gamma\,s_{jc},
\end{equation}
for pointing $j$ and channel $c$: a non-X-ray background of common shape $N_c$, free in each channel and normalized by the $13$--$20\keV$ counts $a_j$ (Appendix~\ref{app:xtend}); a sky continuum, quadratic in energy and folded through the response, with a flat offset; atomic lines where they are expected (cluster lines at the cluster redshift, Galactic lines at $|b|<5^\circ$) and the calibration-source and Ni~K lines; and the Milky-Way decay line.
The Poisson likelihood is maximized by iteratively re-weighted least squares.
Injected signals are recovered to within $6\%$, the significances follow a standard normal distribution, and the errors are inflated by the local root-mean-square of $Z$ (of either sign, over $\pm0.12\keV$ in line energy) where it exceeds unity.

\section{$D$-factors of the pointings}
\label{app:dfactors}

The signal template of each pointing is fixed by its $D$-factors (Sec.~\ref{sec:signal}).
We list them here as columns per steradian, $\bar D=D/\Omega$, where $\Omega=7.5\times10^{-7}\,{\rm sr}$ is the solid angle of the 34 active pixels ($7.3\times10^{-7}\,{\rm sr}$ for the 17 pointings with 33 active pixels).
The values for all 211 pointings are given in the ancillary file \texttt{pointings\_resolve.csv}, and the columns of the existing analyses in Table~\ref{tab:rescale}.

\paragraph{Milky Way.}
For the halo model of Sec.~\ref{sec:signal}, $\bar D_{\rm MW}$ depends only on the angle $\psi$ from the GC (Fig.~\ref{fig:signal}(a)).
The 13 GC pointings have $\bar D_{\rm MW}=(1.9$--$2.8)\times10^{23}\Dunit$, with an exposure-weighted mean of $2.4\times10^{23}\Dunit$ (Table~\ref{tab:dgc}); the other 198 pointings have $(1.1$--$9.1)\times10^{22}\Dunit$, with a median of $1.9\times10^{22}\Dunit$.
Since the limit on $q\Gamma$ scales inversely with the column, these numbers allow a rescaling to other halo models: for the profile of Ref.~\cite{Yin:2025xad}, for example, the columns of the GC pointings are lower by at most $2\%$ and those at $\psi>60^\circ$ by factors of $1.3$--$1.4$ (Appendix~\ref{app:combination}).

\begin{table}[h]
\centering
\caption{The 13 GC pointings: Galactic coordinates, exposure, Milky-Way column per steradian and total hydrogen column adopted for the absorption (Sec.~\ref{sec:analysis}).}
\label{tab:dgc}
\small
\begin{tabular}{llrrrcc}
\toprule
observation & target & $l$ & $b$ & $T$ & $\bar D_{\rm MW}$ & $N_{\rm H}$ \\
 & & [deg] & [deg] & [ks] & [$10^{22}\Dunit$] & [$10^{22}\,{\rm cm^{-2}}$] \\
\midrule
201026010 & Sgr A N1 & $-0.06$ & $0.00$ & 63 & 28.5 & 18 \\
201027010 & Sgr A S1 & $-0.03$ & $-0.09$ & 61 & 26.7 & 18 \\
201028010 & Sgr A S2 & $-0.06$ & $-0.11$ & 60 & 25.4 & 18 \\
201029010 & Sgr A N2 & $-0.06$ & $+0.04$ & 59 & 27.5 & 18 \\
201045010 & Sgr B & $+0.67$ & $-0.03$ & 76 & 18.9 & 42 \\
201045020 & Sgr B & $+0.67$ & $-0.03$ & 42 & 18.9 & 42 \\
201045030 & Sgr B & $+0.67$ & $-0.03$ & 51 & 18.9 & 42 \\
201046010 & Sgr C & $-0.58$ & $-0.06$ & 160 & 19.4 & 42 \\
201052010 & Radio Arc & $+0.12$ & $-0.12$ & 120 & 24.2 & 18 \\
300044010 & Galactic Center 1 & $-0.04$ & $-0.04$ & 131 & 28.2 & 18 \\
300045010 & Galactic Center 2 & $+0.11$ & $-0.09$ & 75 & 25.0 & 18 \\
300045020 & Galactic Center 2 & $+0.11$ & $-0.09$ & 64 & 25.0 & 18 \\
300046010 & Galactic Center 3 & $-0.21$ & $0.00$ & 124 & 23.5 & 18 \\
\bottomrule
\end{tabular}
\end{table}

\paragraph{Galaxy clusters.}
Table~\ref{tab:dcl} lists the 29 MCXC clusters~\cite{Piffaretti:2010my} that lie within $2\theta_{500}$ of 84 pointings ($10.6\Ms$).
The cluster column $\bar D_{\rm cl}$ is the proper surface density of an NFW halo with the mass $M_{500}$ of the catalogue and the concentration of Ref.~\cite{Duffy:2008pz}, integrated along the line of sight to $30\,r_s$ and averaged over the active pixels at the offset of each pointing.
It reaches $1.6\times10^{23}\Dunit$ at the centres of the nearby massive clusters, comparable to the Milky-Way column at $\psi=1.4^\circ$, and falls to a few $10^{21}\Dunit$ in the outskirts.
The last column of the table is the exposure-weighted ratio of the photon fluxes of the cluster line and of the Milky-Way line before absorption,
\begin{equation}
R_{\rm cl}=\frac{\sum_j T_j\,D_{{\rm cl},j}\,(1+z)^{-3}}{\sum_j T_j\,D_{{\rm MW},j}} ,
\end{equation}
where the sums run over the pointings of the cluster.
For the individual pointings this ratio has a median of $3.6$ and a maximum of $13$, and it exceeds unity in $75\%$ of them.
The masses of the catalogue are derived from X-ray luminosities, and the concentration scatters from halo to halo, so that the cluster columns are uncertain by tens of percent; since the cluster lines carry only a small fraction of the information of the archive (Sec.~\ref{sec:information}), our limits are insensitive to this uncertainty.

\begin{table}[tbp]
\centering
\begin{threeparttable}
\caption{Galaxy clusters in the fields of 84 Resolve pointings, ordered by exposure: MCXC name, target of the pointings, redshift, mass, number of pointings, exposure, offsets from the cluster centre, range of the cluster column per steradian over the pointings, exposure-weighted Milky-Way column, and ratio $R_{\rm cl}$ of the cluster and Milky-Way line fluxes, which includes the factor $(1+z)^{-3}$.}
\label{tab:dcl}
\footnotesize
\setlength{\tabcolsep}{4pt}
\begin{tabular}{llccrrcccc}
\toprule
MCXC & target\tnote{a} & $z$ & $M_{500}$ & $N$ & $T$ & offset & $\bar D_{\rm cl}$ & $\bar D_{\rm MW}$ & $R_{\rm cl}$ \\
 & & & [$10^{14}M_\odot$] & & [ks] & [$\theta_{500}$] & \multicolumn{2}{c}{[$10^{22}\Dunit$]} & \\
\midrule
J1230.7+1220 & Virgo (M87) & 0.0036 & 1.21 & 9 & 1101 & 0.01--1.73 & 0.2--14.5 & 1.7 & 4.08 \\
J1921.1+4357 & Abell 2319 & 0.0557 & 5.83 & 10 & 850 & 0.05--1.48 & 0.4--12.4 & 1.9 & 1.37 \\
J0319.7+4130 & Perseus & 0.0179 & 6.15 & 13 & 828 & 0.04--0.31 & 3.6--15.2 & 1.1 & 6.83 \\
J1259.7+2756 & Coma & 0.0231 & 4.28 & 5 & 769 & 0.02--1.30 & 0.5--15.9 & 1.7 & 6.04 \\
J1510.9+0543 & Abell 2029 & 0.0766 & 7.27 & 9 & 754 & 0.10--0.65 & 1.6--10.3 & 2.8 & 1.24 \\
J1248.7$-$4118 & Centaurus & 0.0104 & 1.62 & 2 & 589 & 0.01--0.05 & 9.9--14.6 & 2.4 & 4.87 \\
J1347.4$-$3250 & Abell 3571 & 0.0391 & 4.51 & 4 & 577 & 0.01--0.12 & 7.6--13.9 & 2.8 & 3.58 \\
J1712.4$-$2321 & Ophiuchus & 0.0280 & 5.31 & 3 & 571 & 0.03--1.49 & 0.4--15.0 & 8.7 & 0.85 \\
J2012.5$-$5649 & Abell 3667 & 0.0556 & 5.17 & 3 & 478 & 0.09--0.30 & 3.6--9.9 & 3.6 & 1.42 \\
J0338.4$-$3526 & (NGC 1365 field) & 0.0051 & 0.19 & 2 & 460 & 1.13 & 0.2 & 1.4 & 0.12 \\
J0041.8$-$0918 & Abell 85 & 0.0555 & 5.32 & 2 & 410 & 0.01--0.28 & 3.9--12.8 & 1.5 & 4.24 \\
J1703.8+7838 & Abell 2256 & 0.0581 & 4.25 & 2 & 369 & 0.08--0.13 & 7.3--9.6 & 1.4 & 5.08 \\
J1348.8+2635 & Abell 1795 & 0.0622 & 5.53 & 2 & 339 & 0.01--0.17 & 6.4--12.3 & 1.9 & 4.64 \\
J0909.1$-$0939 & Abell 754 & 0.0542 & 4.48 & 2 & 314 & 0.17 & 6.0 & 1.3 & 3.97 \\
J0918.1$-$1205 & Hydra A & 0.0539 & 3.62 & 2 & 312 & 0.02--0.17 & 5.6--10.9 & 1.3 & 4.87 \\
J0627.2$-$5428 & Abell 3395 & 0.0506 & 2.40 & 1 & 266 & 0.38 & 2.2 & 1.6 & 1.20 \\
J1628.6+3932 & Abell 2199 & 0.0299 & 2.96 & 1 & 251 & 0.00 & 13.0 & 2.1 & 5.73 \\
J1615.7$-$0608 & Abell 2163 & 0.2030 & 11.05 & 1 & 223 & 0.05 & 9.8 & 4.2 & 1.32 \\
J1959.5+4044 & Cygnus A & 0.0561 & 4.22 & 1 & 170 & 0.03 & 11.3 & 1.9 & 4.98 \\
J1349.3$-$3018 & (IC 4329A field) & 0.0160 & 0.30 & 1 & 146 & 0.00 & 6.4 & 2.8 & 2.16 \\
J1336.6$-$3357 & (MCG$-$6-30-15 field) & 0.0123 & 0.13 & 1 & 142 & 0.95 & 0.2 & 2.7 & 0.07 \\
J1510.1+3330 & Abell 2034 & 0.1130 & 4.07 & 1 & 127 & 0.03 & 7.9 & 2.0 & 2.81 \\
J1036.6$-$2731 & Abell 1060 & 0.0126 & 0.99 & 1 & 122 & 0.02 & 10.9 & 1.6 & 6.39 \\
J1558.3+2713 & Abell 2142 & 0.0894 & 8.15 & 1 & 112 & 0.06 & 11.7 & 2.4 & 3.82 \\
J1426.0+3749 & Abell 1914 & 0.1712 & 7.01 & 1 & 112 & 0.04 & 8.4 & 1.8 & 2.87 \\
J1155.3+2324 & Abell 1413 & 0.1427 & 5.55 & 1 & 105 & 0.02 & 8.2 & 1.5 & 3.63 \\
J1516.7+0701 & Abell 2052 & 0.0353 & 2.49 & 1 & 88 & 0.01 & 11.1 & 2.8 & 3.53 \\
J0433.6$-$1315 & Abell 496 & 0.0326 & 2.91 & 1 & 26 & 0.01 & 12.5 & 1.2 & 9.64 \\
J0747.5$-$1917 & PKS 0745$-$19 & 0.1028 & 7.99 & 1 & 24 & 0.02 & 11.6 & 1.2 & 6.91 \\
\bottomrule
\end{tabular}
\begin{tablenotes}\footnotesize
\item[a] Name of the main target of the pointings; names in parentheses are targets other than the cluster that lie within $2\theta_{500}$ of it. The pointings toward Virgo, Coma and Ophiuchus include fields of other targets (NGC~4388, NGC~4192, PG~1211+143; SN~2024iss; V2400~Oph).
\end{tablenotes}
\end{threeparttable}
\end{table}

\section{Comparison with Zadorozhna, Malyshev and Ruchayskiy (2026)}
\label{app:z26}

Ref.~\cite{Zadorozhna:2026cxk} (hereafter Z26) searched for a Milky-Way line at $3.48$--$3.56\keV$ in 60 low count-rate Resolve pointings at $\psi>10^\circ$ ($2.92\Ms$) and reported a residual at $3.531\keV$.

They find local significances of $2.5$--$2.8\sigma$ in the detector-frame stack and $2.6$--$3.0\sigma$ in the Doppler-corrected stack, depending on the line model, and $1.5$--$1.7\sigma$ in the joint fit (their Table~II). The global significance is $2.0\sigma$ over the search band and $2.3$ or $2.5\sigma$ in the narrower windows they tested.
The 38 common pointings account for $98\%$ of their screened exposure. The other 22 are 21 solar-system or special-operations pointings (11 of comet 3I/ATLAS, nine calibration pointings, and one of the Psi Orionis cluster) and a $2.8\,{\rm ks}$ Abell~2319 offset (ObsID 000153100) below our $5\,{\rm ks}$ minimum.
Table~\ref{tab:z26} lists the main differences between the analyses.

\begin{figure}[tbp]
\centering
\includegraphics[width=\textwidth]{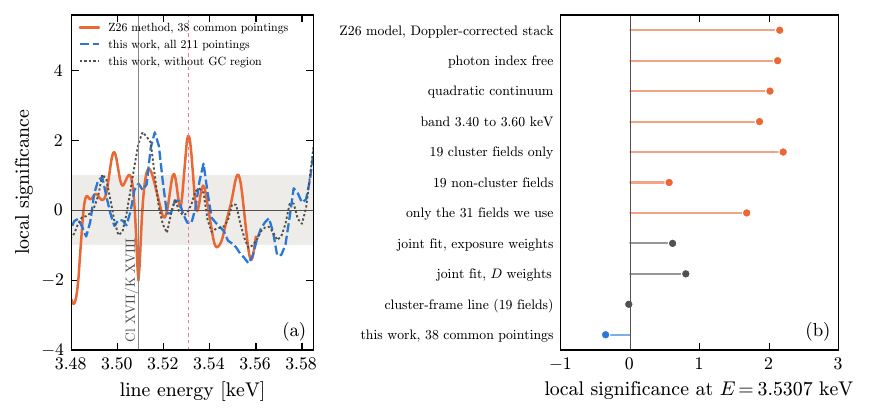}
\caption{(a) Local significance versus line energy for the method of Z26 applied to the 38 common pointings (orange) and for our analysis of all pointings (blue dashed) and without the GC region (dotted); the vertical lines mark $3.5307\keV$ (dashed) and the Cl~XVII/K~XVIII complex (grey). (b) Local significance at $3.5307\keV$ for variations of the Z26 method (orange), joint fits and the cluster-frame line (grey), and our analysis of the common pointings (blue).}
\label{fig:z26}
\end{figure}

\paragraph{Reproduction of the residual.}
Using the Z26 stacking method on the 38 common spectra, we recover their residual at $3.5307\keV$ with a local significance of $2.15\sigma$ (about 20 counts). The result is stable across the continuum and fit-range variants in Fig.~\ref{fig:z26}. The 19 pointings with a cluster in the field give $2.2\sigma$, including $1.9\sigma$ from four Perseus offsets. The other 19 give $0.6\sigma$. Z26 also note the contribution of cluster fields. Our joint fits with separate continua and a line shared by exposure or expected signal give $0.6$--$0.8\sigma$.

\paragraph{Test with separate observations.}
Under the Z26 Milky-Way signal hypothesis and sky cut ($\psi>10^\circ$), the 153 pointings outside their sample ($22.5\Ms$) disfavour a decay line with the strength inferred from the Z26 excess counts at $4.5\sigma$ ($3.7\sigma$ expected from background-only spectra in the same fitting windows).
The Z26 exposure-weighted column, $2.13\times10^{22}\Dunit$, agrees with ours for the common pointings to within $0.5\%$. The strength inferred from the Z26 excess counts corresponds to $\sinth\simeq2.0\times10^{-10}$ in our normalization, using $A\,\Omega=7.7\times10^{-5}\,{\rm cm^2\,sr}$ at $3.5\keV$ to include photons scattered into the 35-pixel array from outside the $1.8'$ disk~\cite{XRISM:2025lzv}, compared with $5.6\times10^{-5}\,{\rm cm^2\,sr}$ in Z26.
Table~\ref{tab:z26-likelihood} gives the results for other data selections and for the quoted mixing angle, $\sinth=(2.7\pm1.0)\times10^{-10}$.

\begin{table}[h]
\centering
\caption{Main differences between Z26~\cite{Zadorozhna:2026cxk} and this work.}
\label{tab:z26}
\small
\begin{tabular}{>{\raggedright\arraybackslash}p{0.15\textwidth}>{\raggedright\arraybackslash}p{0.38\textwidth}>{\raggedright\arraybackslash}p{0.38\textwidth}}
\toprule
 & Z26 & this work \\
\midrule
data & 60 lowest count-rate pointings at $\psi>10^\circ$; $2.92\Ms$ & 211 pointings including the GC; $28.1\Ms$ \\
continuum & power law with fixed index, $3.43$--$3.57\keV$ & polynomial $\times$ effective area in windows of $\geq80\eV$, per pointing \\
atomic lines & K~XVIII and Cl~XVII/K~XVIII fitted & AtomDB lines masked \\
signal & Milky-Way line, unresolved or $\sigma_E=2\eV$ & Milky-Way and cluster lines, Jeans widths \\
combination & stacked spectra; joint fit & joint per-pointing likelihood \\
halo & NFW, $r_s=20\,$kpc, $\rho_\odot=0.4\,{\rm GeV\,cm^{-3}}$, $R_\odot=8.2\,$kpc & the same, with $R_\odot=8.1\,$kpc \\
limits & $2\sigma$ and $3\sigma$ & one-sided $95\%$ \\
\bottomrule
\end{tabular}
\end{table}

\begin{table}[tbp]
\centering
\caption{Values of $\sqrt{\Delta C}$ relative to the best fit for two benchmark line strengths, expressed as $\sinth$ in our normalization. The full signal model includes the Milky-Way and cluster lines. With this model the full archive gives $Z=-0.3$ and a $95\%$ upper limit $\sinth<3.1\times10^{-11}$ ($5.6\times10^{-11}$ without the GC region). For the common pointings, the local $Z$ is $-0.4$ with the full model and $-0.1$ with the Milky-Way line alone.}
\label{tab:z26-likelihood}
\small

\begin{tabular}{@{}lcc@{}}
\toprule
 & Excess counts (our response) & Quoted mixing angle \\
Sample & $\simeq2.0\times10^{-10}$ & $2.7\times10^{-10}$ \\
\midrule
\multicolumn{3}{@{}l}{\emph{Milky-Way line and Z26 sky cut}} \\
All usable pointings (189) & $5.5$ & $6.9$ \\
Outside the Z26 sample (153) & $4.5$ & $5.6$ \\
Outside the Z26 sample, no cluster in field (92) & $4.3$ & $5.3$ \\
Common pointings (36) & $3.1$ & $4.0$ \\
\addlinespace
\multicolumn{3}{@{}l}{\emph{Full signal model}} \\
Full archive & $7.3$ & $9.5$ \\
Full archive, without the GC region & $5.3$ & $7.0$ \\
Outside the Z26 sample & $6.5$ & $8.5$ \\
Outside the Z26 sample, without the GC region & $4.2$ & $5.7$ \\
Common pointings (31) & $3.2$ & $4.1$ \\
\bottomrule
\end{tabular}
\end{table}

\section{Modelling the K~XVIII lines at $3.5\keV$}
\label{app:kxviii}

Our analysis masks atomic lines (Sec.~\ref{sec:analysis}), whereas the analyses of the $3.5\keV$ line model the nearby lines of K~XVIII, Cl~XVII and Ar~XVII~\cite{Bulbul:2014sua,Jeltema:2014qfa,Hitomi:2016mun,XRISM:2025lzv,Zadorozhna:2026cxk}.
In our analysis the K~XVIII lines, whose equivalent widths stay below $3\eV$, would be masked where they are detected above $3\sigma$, which is the case in none of the pointings; their energies are masked only where a strong line at the other redshift falls on them ($31$ pointings at $z=0$ and $31$ at the cluster redshift).
We therefore repeat the analysis at $E=3.47$--$3.58\keV$ with the K~XVIII triplet and the Cl~XVII Ly$\beta$ doublet modelled in all pointings.
Its lines z, y, x and w, at $3.4723$, $3.4930$, $3.4965$ and $3.5105\keV$, and the Cl~XVII Ly$\beta$ doublet at $3.5077$ and $3.5088\keV$, $2.8$ and $1.7\eV$ below w~\cite{Smith:2001he,Foster:2012hy}, are added to the background of each window as Gaussians with free amplitudes of either sign (one for the doublet, whose lines are in the ratio $1:2$), at $z=0$ and, in the cluster pointings, at the redshift of the cluster, with the core of the line spread function broadened by a velocity dispersion of $150\,{\rm km\,s^{-1}}$; everything else, including the masks of the strong lines, is as in Sec.~\ref{sec:analysis}.
To estimate the systematic uncertainty we shift the modelled lines by $\pm1\eV$, the uncertainty of the energy scale at these energies~\cite{XRISM:2024dco,XRISM:2025lzv}, and use velocity dispersions of $50$ and $300\,{\rm km\,s^{-1}}$.
We also constrain the amplitudes to be $\geq0$; since they can then absorb only upward fluctuations, the profile likelihood of a decay line within about $30\eV$ of the modelled lines is skewed toward positive amplitudes.

\begin{figure}[tbp]
\centering
\includegraphics[width=\textwidth]{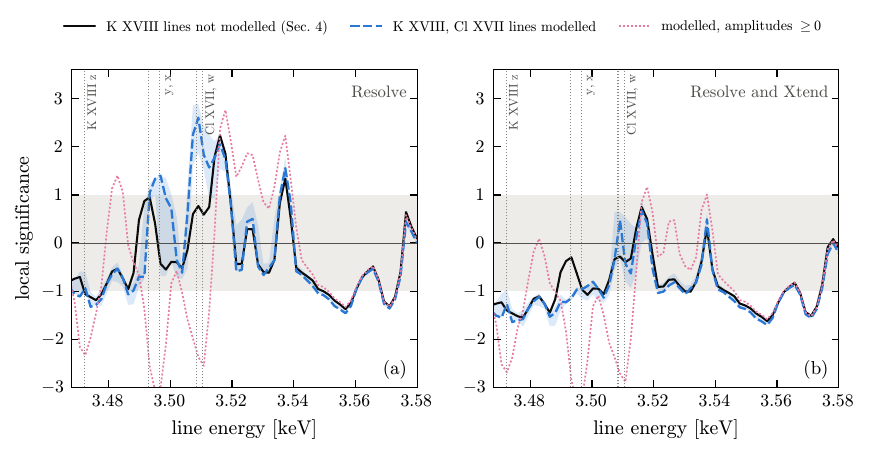}
\caption{Local significance at $E=3.47$--$3.58\keV$ with Resolve (a) and with Resolve and Xtend (b), with the K~XVIII and Cl~XVII lines not modelled (black; Sec.~\ref{sec:results}), modelled in all pointings (blue dashed) and modelled with amplitudes $\geq0$ (magenta dotted). The band spans the variations of Table~\ref{tab:kxviii}, and the vertical dotted lines mark the K~XVIII and Cl~XVII lines at $z=0$.}
\label{fig:kxviii}
\end{figure}

Fig.~\ref{fig:kxviii} and Table~\ref{tab:kxviii} show the results.
With the lines modelled, the same $173$ pointings are used at $3.516\keV$, and the excess there changes from $Z=2.2$ to $2.1$ ($1.5$--$2.3$ with the variations), with $\sinth=(5.6\pm2.7)\times10^{-11}$; at $3.514$--$3.58\keV$ the significance changes by less than $0.4$.
Within a few eV of the modelled lines a decay line cannot be separated from them, and $Z$ reaches $2.6$ ($1.9$--$2.9$) at $3.509\keV$, between the Cl~XVII doublet and w, where the analysis without the modelled lines gives $0.8$.
The GC pointings give $Z=2.0$ ($1.9$--$2.2$) instead of $2.1$, and the cluster and the other pointings $0.7$ and $0.5$ instead of $1.0$ and $0.5$.
With Xtend the significance at $3.516\keV$ is $0.7$ ($0.0$--$0.9$), the same as without modelling, and the reported strength, $\sinth=7\times10^{-11}$, is disfavoured there by $3.1\sigma$ ($2.9$--$3.3\sigma$) instead of $2.9\sigma$, and by at least $2.7\sigma$ over $3.51$--$3.58\keV$ in all variations.
With the amplitudes constrained to be $\geq0$, $Z$ is raised by up to $2.0$ at $3.516$--$3.54\keV$ (dotted line in Fig.~\ref{fig:kxviii}): it is $2.4$ at $3.516\keV$ and $2.8$ at $3.518\keV$, and with Xtend the reported strength is disfavoured by at least $2.6\sigma$ over $3.51$--$3.58\keV$.
Modelling the K~XVIII and Cl~XVII lines thus leaves the excess seen by Resolve and the conclusions of Sec.~\ref{sec:results} essentially unchanged; the main systematic uncertainty is the width of the modelled lines, which changes $Z$ at $3.516\keV$ by up to $0.5$.

\begin{table}[tbp]
\centering
\caption{Results at $E=3.516\keV$ with the K~XVIII lines not modelled (Sec.~\ref{sec:results}) and modelled in all pointings: number of pointings used $N$, local significance $Z_{\rm R}$ and best fit of $\sinth$ with Resolve, local significance $Z_{\rm R+X}$ with Resolve and Xtend, and the significance at which $\sinth=7\times10^{-11}$ is disfavoured with Resolve and Xtend. The variations shift the modelled lines by $\pm1\eV$, change their velocity dispersion from $150$ to $50$ or $300\,{\rm km\,s^{-1}}$, or constrain their amplitudes to be $\geq0$.}
\label{tab:kxviii}
\begin{tabular}{lccccc}
\hline
 & $N$ & $Z_{\rm R}$ & $\sinth$ [$10^{-11}$] & $Z_{\rm R+X}$ & $7\times10^{-11}$ disfavoured \\
\hline
not modelled & $173$ & $2.24$ & $6.0$ & $0.75$ & $2.9\sigma$ \\
modelled & $173$ & $2.05$ & $5.6$ & $0.67$ & $3.1\sigma$ \\
modelled, $+1\eV$ & $173$ & $2.18$ & $6.3$ & $0.63$ & $2.9\sigma$ \\
modelled, $-1\eV$ & $173$ & $2.09$ & $5.3$ & $0.91$ & $3.1\sigma$ \\
modelled, $50\,{\rm km\,s^{-1}}$ & $173$ & $2.27$ & $6.3$ & $0.74$ & $2.9\sigma$ \\
modelled, $300\,{\rm km\,s^{-1}}$ & $173$ & $1.54$ & $4.9$ & $0.00$ & $3.3\sigma$ \\
modelled, amplitudes $\geq0$ & $173$ & $2.38$ & $6.4$ & $0.85$ & $2.8\sigma$ \\
\hline
\end{tabular}
\end{table}

\section{Limits at representative masses}
\label{app:tables}

Table~\ref{tab:limits} lists our $95\%$ limits (Resolve and Xtend) as medians over $1\keV$-wide mass bins, together with the strongest of the existing limits of Sec.~\ref{sec:results} in our halo model.
At individual masses the limits can differ from these medians by a factor of about two; the full curves and profile likelihoods are provided as ancillary files.

\begin{table}[h]
\centering
\begin{threeparttable}
\caption{Medians over $m\pm0.5\keV$ of the one-sided $95\%$ limits of this work (Resolve and Xtend), of the strongest existing limit (rescaled to our halo model, Appendix~\ref{app:combination}) and of the ratio of ours to it, and of our limits on $\sinth$ and on the photon emission rate.}
\label{tab:limits}
\small
\begin{tabular}{rcccccc}
\toprule
$m$ & $\gagg$ & existing $\gagg$ & ratio\tnote{a} & $\sinth$ & $(q\Gamma)^{-1}$ & coverage\tnote{b} \\
{[keV]} & [GeV$^{-1}$] & [GeV$^{-1}$] & & & [yr] & \\
\midrule
5 & $6.9\times10^{-18}$ & $2.7\times10^{-18}$ & 2.5 & $1.8\times10^{-10}$ & $2.9\times10^{20}$ & 0.66 \\
6 & $4.5\times10^{-18}$ & $1.6\times10^{-18}$ & 2.4 & $6.6\times10^{-11}$ & $5.2\times10^{20}$ & 0.77 \\
7 & $3.5\times10^{-18}$ & $1.3\times10^{-18}$ & 2.7 & $2.6\times10^{-11}$ & $4.9\times10^{20}$ & 0.87 \\
8 & $3.0\times10^{-18}$ & $1.1\times10^{-18}$ & 2.7 & $1.5\times10^{-11}$ & $4.5\times10^{20}$ & 0.78 \\
10 & $2.2\times10^{-18}$ & $8.7\times10^{-19}$ & 2.3 & $5.4\times10^{-12}$ & $4.5\times10^{20}$ & 1.00 \\
12 & $1.6\times10^{-18}$ & $1.1\times10^{-18}$ & 1.5 & $2.0\times10^{-12}$ & $4.6\times10^{20}$ & 0.92 \\
14 & $1.3\times10^{-18}$ & $8.0\times10^{-19}$ & 1.7 & $1.0\times10^{-12}$ & $4.2\times10^{20}$ & 0.75 \\
16 & $1.4\times10^{-18}$ & $5.3\times10^{-19}$ & 2.5 & $8.1\times10^{-13}$ & $2.8\times10^{20}$ & 0.38 \\
18 & $1.2\times10^{-18}$ & $4.6\times10^{-19}$ & 2.5 & $5.2\times10^{-13}$ & $2.4\times10^{20}$ & 0.75 \\
20 & $1.1\times10^{-18}$ & $5.7\times10^{-19}$ & 1.9 & $3.3\times10^{-13}$ & $2.2\times10^{20}$ & 1.00 \\
23 & $1.0\times10^{-18}$ & $2.9\times10^{-19}$ & 3.5 & $2.3\times10^{-13}$ & $1.6\times10^{20}$ & 0.87 \\
\bottomrule
\end{tabular}
\begin{tablenotes}\footnotesize
\item[a] Median of the ratio of our limit on $\gagg$ to the strongest existing limit.
\item[b] Fraction of the masses in the bin at which our limit is defined (Sec.~\ref{sec:analysis}); at the other masses the line centre is masked in all pointings.
\end{tablenotes}
\end{threeparttable}
\end{table}

\section{Combination with existing limits}
\label{app:combination}

Limits can be compared and combined only if they refer to the same dark matter distribution and statistical convention.
The existing X-ray limits and ours are all one-sided $95\%$ limits, but the existing analyses use different halo models and sky regions; we therefore express all of them in our halo model (Sec.~\ref{sec:signal}).
We use the limits tabulated in the AxionLimits database (version of January 2026): XMM-Newton blank-sky data~\cite{Foster:2021ngm}, NuSTAR~\cite{Perez:2016tcq,Ng:2019gch,Roach:2022lgo} and eROSITA~\cite{Fong:2024qeq}.
In addition we include the limit from 11 years of NuSTAR stray-light data~\cite{Krivonos:2024yvm}, which is not tabulated: we read the $95\%$ limit on $\sinth$ from Fig.~1 of that reference and convert it to $\gagg$ at equal photon emission rate, $2\Gamma_a=\Gamma_\nu$.
The analyses of Refs.~\cite{Jeesun:2026ryo,TerolCalvo:2026nlr} are not included (Sec.~\ref{sec:results}).

\begin{figure}[tbp]
\centering
\includegraphics[width=\textwidth]{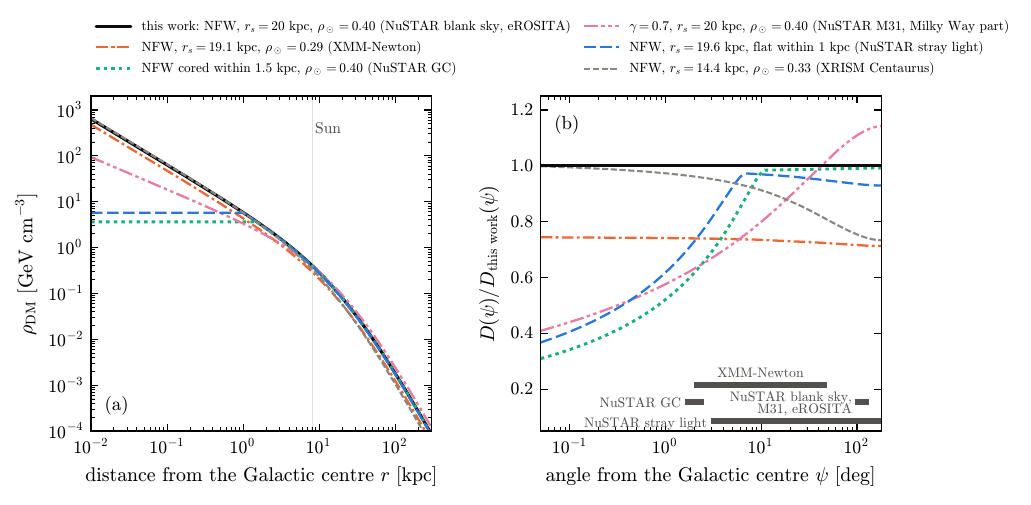}
\caption{Milky-Way halo models of this work and of the existing analyses, and that of Ref.~\cite{Yin:2025xad}. (a) Dark matter density versus the distance from the GC. (b) Column density relative to ours versus the angle from the GC; the bars mark the sky regions of the existing analyses.}
\label{fig:halos}
\end{figure}

\paragraph{Common halo model.}
For each existing analysis we compute the column of its own halo model over its own sky region, $\bar D_{\rm pub}$, and that of our halo model over the same region, $\bar D$.
Since the flux limit does not depend on the halo model, the published limit on $\Gamma$ becomes $\Gamma\,\bar D_{\rm pub}/\bar D$ in our model, and that on $\gagg$ is multiplied by $(\bar D_{\rm pub}/\bar D)^{1/2}$ (Table~\ref{tab:rescale} and Fig.~\ref{fig:halos}).
For XMM-Newton~\cite{Foster:2021ngm} we subtract the column of the background region from that of each ring, as in the original analysis, and weight the rings by solid angle (other weights change the factor by less than $1\%$); for NuSTAR we use the columns at $\psi=2^\circ$~\cite{Perez:2016tcq} and $100^\circ$~\cite{Roach:2022lgo}, which reproduce the published values to $3\%$, and rescale only the Milky-Way part ($55\%$) of the M31 signal~\cite{Ng:2019gch}; for the stray-light analysis~\cite{Krivonos:2024yvm}, which covers the sky at $|b|>3^\circ$, we use the angle at which the column of its profile equals its exposure-weighted mean, $\psi=74^\circ$ (a uniform average over the sky at $|b|>3^\circ$ gives the same factor to $1\%$).
The NuSTAR limit of the AxionLimits compilation is the envelope of Refs.~\cite{Perez:2016tcq,Ng:2019gch,Roach:2022lgo}; following their comparisons, we attribute it to Ref.~\cite{Roach:2022lgo} at $m<12$ and $15$--$18\keV$ and to Ref.~\cite{Ng:2019gch} elsewhere (other attributions change our results by at most $3\%$).
Since the data of Ref.~\cite{Krivonos:2024yvm} include those of Ref.~\cite{Roach:2022lgo}, the NuSTAR limits are not independent; we do not multiply their likelihoods but use, at each mass, the stronger of the two NuSTAR limits.
Our halo model reproduces the column of Ref.~\cite{Roach:2022lgo}, whose limit is therefore unchanged, and the limits of Refs.~\cite{Ng:2019gch,Fong:2024qeq,Krivonos:2024yvm} change by about $3\%$ or less in $\gagg$.
The limits of XMM-Newton~\cite{Foster:2021ngm} and of the NuSTAR GC analysis~\cite{Perez:2016tcq} become stronger by $14\%$ and $22\%$, because our columns over their sky regions are larger than those of their halo models, which have a lower local density and a core, respectively.

\begin{table}[h]
\centering
\begin{threeparttable}
\caption{Rescaling of the existing limits to our halo model. $\bar D_{\rm pub}$ and $\bar D$ are the columns per steradian of the published halo model and of ours over the sky region of each analysis, in units of $10^{22}\Dunit$; the last column is the factor $(\bar D_{\rm pub}/\bar D)^{1/2}$ that multiplies the published limit on $\gagg$; $\psi$ is the angle from the GC.}
\label{tab:rescale}
\footnotesize
\setlength{\tabcolsep}{2.6pt}
\begin{tabular}{lllccccccc}
\toprule
analysis & sky region & profile\tnote{a} & $r_s$ & $\rho_\odot$ & $R_\odot$ & $\bar D_{\rm pub}$ & $\bar D$ & $\bar D_{\rm pub}/\bar D$ & $\gagg$ \\
\midrule
XMM-Newton~\cite{Foster:2021ngm} & rings at $\psi<48^\circ$\tnote{b} & NFW & 19.1 & 0.29 & 8.13 & 2.70 & 3.67 & 0.74 & 0.86 \\
NuSTAR GC~\cite{Perez:2016tcq} & $\psi\simeq2^\circ$ & NFW, core $1.5\,$kpc & 20 & 0.40 & 8.0 & 8.95 & 14.55 & 0.61 & 0.78 \\
NuSTAR M31~\cite{Ng:2019gch} & $\psi=119^\circ$ & $\gamma=0.7$ & 20 & 0.40 & 8.0 & 1.44 & 1.28 & 1.06\tnote{c} & 1.03 \\
NuSTAR blank sky~\cite{Roach:2022lgo} & $\psi\simeq100^\circ$ & NFW & 20\tnote{d} & 0.40 & 8.1 & 1.49 & 1.49 & 1.00 & 1.00 \\
NuSTAR stray light~\cite{Krivonos:2024yvm} & $|b|>3^\circ$\tnote{e} & NFW, flat $<1\,$kpc & 19.6 & 0.36 & 8.5 & 1.86 & 1.98 & 0.94 & 0.97 \\
eROSITA~\cite{Fong:2024qeq} & eFEDS, $\psi\simeq125^\circ$ & NFW & 20 & 0.40 & 8.5 & 1.27 & 1.23 & 1.03 & 1.02 \\
\bottomrule
\end{tabular}
\begin{tablenotes}\footnotesize
\item[a] Halo model of the analysis, with $r_s$ and $R_\odot$ in kpc and $\rho_\odot$ in GeV\,cm$^{-3}$. Ours: NFW, $20$, $0.40$, $8.1$.
\item[b] Width $6^\circ$, $|b|\geq2^\circ$; the columns are those of the rings minus that of the background region at $\psi=114^\circ$--$180^\circ$, combined as the root-mean-square weighted by the solid angles of the rings, since the combined limit on $\Gamma$ scales as $(\sum_i\Omega_i\bar D_i^2)^{-1/2}$.
\item[c] Columns of the Milky-Way part; the M31 halo, about $45\%$ of the signal, is not rescaled, which gives the quoted factor.
\item[d] Not quoted in Ref.~\cite{Roach:2022lgo}; the column is insensitive to it at $\psi\simeq100^\circ$.
\item[e] Exposure-weighted mean of Ref.~\cite{Krivonos:2024yvm}; the profile is that of Ref.~\cite{McMillan:2016jtx} with a constant density within $1\,$kpc.
\end{tablenotes}
\end{threeparttable}
\end{table}

\paragraph{Comparison.}
In our halo model our limit is a factor of $2.5$ above the strongest existing one in the median over all masses ($2.2$ without Ref.~\cite{Krivonos:2024yvm}, and $2.3$ if the existing limits are taken as published), and it is the strongest at $1.5\%$ of the masses, by up to a factor of $1.52$ at $m=14.5\keV$, all at downward fluctuations of our data; at the sensitivity expected without a signal it lies above the strongest existing limit at every mass, by at least a factor of $1.16$ (at $m\simeq12\keV$).
The strongest existing limit is that of Ref.~\cite{Krivonos:2024yvm} at $34\%$ of the masses, of XMM-Newton at $28\%$, of eROSITA at $24\%$ and of the other NuSTAR analyses at $14\%$.

\paragraph{Likelihoods and combination.}
We approximate the likelihood of each existing analysis by a Gaussian in $q\Gamma$ centred at zero, whose width is its rescaled limit divided by $1.645$, and add our full Resolve profile likelihood and the Xtend likelihood.
We define the improvement as the ratio of the limit on $\gagg$ from the existing analyses alone to the combined limit.
It exceeds $1.05$ at $21\%$ of the masses and reaches $1.63$, i.e.\ a limit lower by $39\%$, at $m=14.5\keV$ (Table~\ref{tab:combined}); its median is $1.01$.
The maximum occurs where our data have their largest downward fluctuation ($Z=-3.0$), and the improvement falls to $0.78$ at $m=12.21\keV$, where our data fluctuate upward ($Z=3.2$), as expected when the best fits are included.
At the sensitivity expected without a signal, i.e.\ with our likelihood also replaced by a Gaussian centred at zero whose width is our expected error, the improvement has a median of $1.004$, exceeds $1.05$ at $3.2\%$ of the masses and is at most $1.10$, at $m\simeq14.6\keV$ (Fig.~\ref{fig:combined}(b)).

\begin{table}[h]
\centering
\begin{threeparttable}
\caption{Combination with the existing limits on our halo model (all limits one-sided $95\%$): medians over $m\pm0.5\keV$ of the strongest existing limit, of the combination of the existing limits, of our limit (Table~\ref{tab:limits}) and of the combined limit, and the median and maximum, within each bin, of the improvement due to the XRISM data (ratio of the limits without and with XRISM).}
\label{tab:combined}
\small
\begin{tabular}{rcccccc}
\toprule
$m$ & strongest existing & existing, combined & this work & combined & \multicolumn{2}{c}{improvement} \\
{[keV]} & [GeV$^{-1}$] & [GeV$^{-1}$] & [GeV$^{-1}$] & [GeV$^{-1}$] & median & max \\
\midrule
 5 & $2.7\times10^{-18}$ & $2.6\times10^{-18}$ & $6.9\times10^{-18}$ & $2.5\times10^{-18}$ & 1.00 & 1.11 \\
 6 & $1.6\times10^{-18}$ & $1.6\times10^{-18}$ & $4.5\times10^{-18}$ & $1.6\times10^{-18}$ & 1.01 & 1.26 \\
 7 & $1.3\times10^{-18}$ & $1.3\times10^{-18}$ & $3.5\times10^{-18}$ & $1.2\times10^{-18}$ & 1.01 & 1.07 \\
 8 & $1.1\times10^{-18}$ & $1.1\times10^{-18}$ & $3.0\times10^{-18}$ & $1.0\times10^{-18}$ & 1.00 & 1.14 \\
10 & $8.7\times10^{-19}$ & $7.9\times10^{-19}$ & $2.2\times10^{-18}$ & $8.0\times10^{-19}$ & 0.99 & 1.18 \\
12 & $1.1\times10^{-18}$ & $1.0\times10^{-18}$ & $1.6\times10^{-18}$ & $9.8\times10^{-19}$ & 1.02 & 1.39 \\
14 & $8.0\times10^{-19}$ & $7.9\times10^{-19}$ & $1.3\times10^{-18}$ & $7.3\times10^{-19}$ & 1.00 & 1.53 \\
16 & $5.3\times10^{-19}$ & $5.3\times10^{-19}$ & $1.4\times10^{-18}$ & $5.2\times10^{-19}$ & 1.00 & 1.15 \\
18 & $4.6\times10^{-19}$ & $4.6\times10^{-19}$ & $1.2\times10^{-18}$ & $4.6\times10^{-19}$ & 1.00 & 1.18 \\
20 & $5.7\times10^{-19}$ & $5.7\times10^{-19}$ & $1.1\times10^{-18}$ & $5.5\times10^{-19}$ & 1.02 & 1.25 \\
23 & $2.9\times10^{-19}$ & $2.9\times10^{-19}$ & $1.0\times10^{-18}$ & $2.9\times10^{-19}$ & 1.00 & 1.04 \\
\bottomrule
\end{tabular}
\end{threeparttable}
\end{table}

\paragraph{Limitations.}
The published limits do not determine the likelihoods of the existing analyses: their best fits are not known, and some of the limits are power-constrained, so that a Gaussian centred at zero is only an approximation.
If each existing analysis had fluctuated by $+1\sigma$ ($-1\sigma$) at the same published limit, the improvement at $m=14.5\keV$ would be $1.32$ ($1.96$) instead of $1.63$.
Without Ref.~\cite{Krivonos:2024yvm}, whose limit we read from a figure, the improvement has the same maximum and exceeds $1.05$ at $27\%$ of the masses.
A precise combination requires the likelihoods of the existing analyses; we provide ours as ancillary files.

\paragraph{Other halo models.}
Our limits can be translated to another halo model with the $D$-factors of Appendix~\ref{app:dfactors}.
Repeating the analysis with the signal of every pointing rescaled to the halo model of Ref.~\cite{Yin:2025xad}, our limits on $\gagg$ are weaker by $9\%$ at $m<8\keV$, $5\%$ at $8$--$16\keV$ and $3\%$ above, because only the columns away from the GC are lower in that model; for the halo models of Refs.~\cite{Foster:2021ngm} and~\cite{Perez:2016tcq} they are weaker by $15$--$17\%$ and by $2$--$20\%$, respectively.
The existing limits change as well, and the maximal improvement of the combination becomes $1.66$, $1.55$ and $1.44$ in these three halo models: the comparison between the analyses depends little on the halo model as long as it is common to all of them.

\section{Xtend background}
\label{app:xtend}

\begin{figure}[h]
\centering
\includegraphics[width=\textwidth]{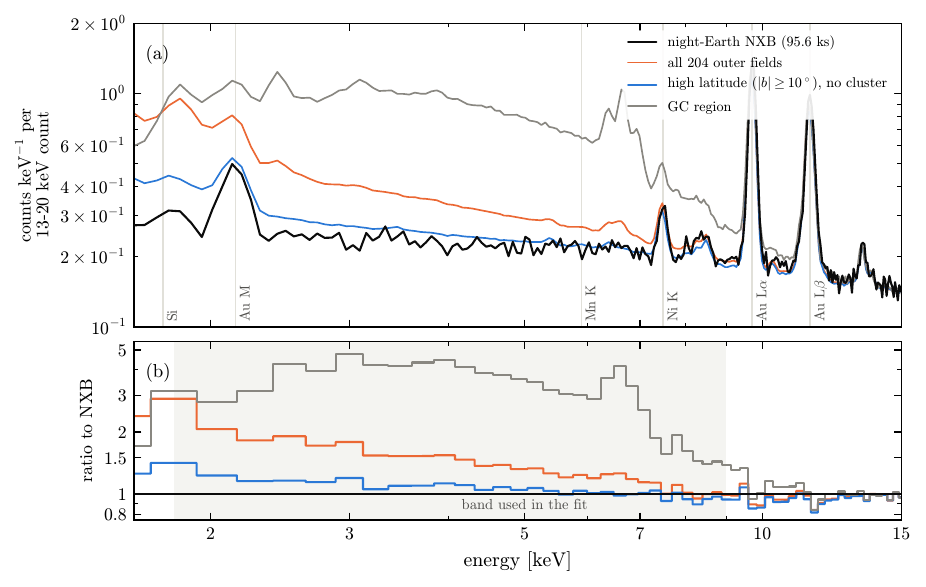}
\caption{(a) Stacked Xtend outer-field spectra of all 204 pointings, of the high-latitude pointings without a cluster and of the GC region, normalized by their $13$--$20\keV$ counts, compared with the average night-Earth NXB normalized in the same way; vertical lines mark the instrumental lines. (b) Ratio of the stacked spectra to the NXB.}
\label{fig:xtend_nxb}
\end{figure}

Our Xtend model (Sec.~\ref{sec:analysis}) assumes that the NXB of the outer field has a spectral shape common to all pointings, with a normalization given in each pointing by its $13$--$20\keV$ counts.
Fig.~\ref{fig:xtend_nxb} compares the stacked outer-field spectra with the average night-Earth NXB spectrum of Xtend distributed by the XRISM Guest Observer Facility\footnote{\url{https://heasarc.gsfc.nasa.gov/docs/xrism/proposals/responses.html}.} ($95.6\,$ks of night-Earth data; the exposure of $5.3\Ms$ given in the file includes an area scaling), all normalized by their $13$--$20\keV$ counts.
For the high-latitude pointings without a cluster, the stack agrees with the NXB to within $5\%$ at $5$--$8\keV$, including the Ni~K line, exceeds it by $8$--$16\%$ at $2$--$5\keV$ owing to the cosmic X-ray background, and is $4$--$10\%$ below it at $8$--$12\keV$; toward the GC the total is $3$--$4.4$ times the NXB at $2$--$7\keV$.
The in-orbit background of Xtend is described in Ref.~\cite{Uchida:2025wfx}.
We nevertheless leave the common shape free in each channel, because the joint fit is sensitive to deviations of a few per cent; its smooth part is then degenerate with the sky continua and only its narrow structure is determined, which suffices for a line search, since a decay line varies between pointings in proportion to $D$.

 \bibliographystyle{JHEP}\bibliography{main}

\end{document}